\documentclass[
    twocolumn,
    prl,
    superscriptaddress,
    longbibliography,
    floatfix,
]{revtex4-1}
\usepackage{amsmath}
\usepackage{amssymb}
\usepackage{graphicx}
\usepackage[usenames,dvipsnames]{xcolor}
\usepackage[
    colorlinks=true,
    linkcolor=BrickRed,
    citecolor=NavyBlue,
    urlcolor=NavyBlue,
    breaklinks=true
]{hyperref}
\usepackage{orcidlink}
\usepackage[utf8]{inputenc}

\begin{document}

\title{Quasinormal modes of Reissner--Nordstr\"om and Kerr--Newman black holes:\\ Interplay between Matsubara frequency and algebraically special frequency}

\author{Kei-ichiro Kubota \orcidlink{0000-0002-1576-4332}}
\affiliation{Institute for Cosmic Ray Research, The University of Tokyo,
5-1-5 Kashiwanoha, Kashiwa, Chiba 277-8582, Japan}
\affiliation{Department of Physics, Tokyo Metropolitan University, 1-1 Minami-Osawa, Hachioji, Tokyo 192-0397, Japan}

\author{Koutarou Kyutoku \orcidlink{0000-0003-3179-5216}}
\affiliation{Department of Physics, Graduate School of Science, Chiba University, Chiba 263-8522, Japan}
\affiliation{RIKEN Center for Interdisciplinary Theoretical and Mathematical Sciences (iTHEMS), Wako, Saitama 351-0198, Japan}

\author{Hayato Motohashi \orcidlink{0000-0002-4330-7024}}
\affiliation{Department of Physics, Tokyo Metropolitan University, 1-1 Minami-Osawa, Hachioji, Tokyo 192-0397, Japan}

\date{\today}

\begin{abstract}
   We compute gravitational-led $\ell=m=2$ quasinormal modes of Reissner--Nordstr\"om and Kerr--Newman black holes using Leaver’s continued-fraction method, including quasinormal modes on the adjacent Riemann sheet. For Reissner--Nordstr\"om black holes, we find quasinormal modes emerging from the adjacent Riemann sheet whose damping rates decrease rapidly with increasing charge, eventually becoming comparable to those of low overtones on the physical sheet, thereby reshuffling the damping hierarchy and completing the zero-damped mode towers near extremality. The quasinormal modes touch the negative imaginary axis only at the Matsubara frequencies of the Hawking temperature and, with one exception, cross it where a Matsubara frequency coincides with the algebraically special frequency. We derive a Teukolsky--Starobinsky identity that defines the algebraically special frequency of Kerr--Newman black holes and find that quasinormal modes pass through the points where the two frequencies coincide.
\end{abstract}

\maketitle

\textit{Introduction.---}
The Kerr--Newman (KN) metric~\cite{Newman:1965my} describes a stationary, asymptotically flat black hole with mass, spin, and charge in Einstein--Maxwell theory. The background field couples its gravitational and electromagnetic perturbations, and for decades no separation of the coupled system was known~\cite{Chandrasekhar:1985kt,Berti:2009kk,Berti:2025hly}. The quasinormal-mode (QNM) spectrum, for instance, had to be studied with approximations~\cite{Dudley:1977zz,Berti:2005eb,Saha:2025nsg,Kokkotas:1993ef,Silva:2025khf}, expansions in the spin or the charge~\cite{Pani:2013ija,Pani:2013wsa,Mark:2014aja}, and direct solutions of the coupled partial differential equations~\cite{Dias:2015wqa,Dias:2021yju,Dias:2022oqm,Pombo:2026xsj}.

Hintz has recently separated the coupled radiative perturbations~\cite{Hintz:2026jiw}. The separation has since been reformulated in variables regular as the charge vanishes~\cite{Motohashi:2026wac}, extended to KN--(anti-)de Sitter black holes~\cite{Yoshida:2026yly,Zhao:2026gen}, singly spinning Myers--Perry black holes~\cite{Santos:2026pbu}, and massive spin-2 fields on Kerr~\cite{Dias:2026zri}, applied to the tidal Love numbers~\cite{Chakraborty:2026kyf}, and used for QNM calculations, including KN--de Sitter QNMs~\cite{Sarkar:2026xkq} and excitation factors and exceptional points (EPs) in the spin--charge plane~\cite{Destounis:2026ljd,Zhao:2026nce}. EPs have also been found with the coupled equations~\cite{Arcos:2026eis} and for a massive scalar field~\cite{Cavalcante:2026vgr}. The ringdown at an EP has been computed for KN--de Sitter black holes~\cite{Destounis:2026xvd}, and the spectral instability~\cite{Destounis:2026qne} and the effective-field-theory corrections to QNM frequencies~\cite{Boyce:2026pss} have been shown to be enhanced near EPs. The calculations with the separated equations use spectral methods~\cite{Destounis:2026ljd,Zhao:2026nce,Sarkar:2026xkq} and direct integration~\cite{Sarkar:2026xkq}.

For Kerr black holes, structures beyond the ordinary overtone sequence are known. The frequency-domain problem has a branch cut along the negative imaginary axis (NIA), and an ``unconventional'' Schwarzschild resonance lies on the adjacent Riemann sheet, which is reached from the physical sheet across the NIA~\cite{Leung:2003eq,Chen:2025sbz}. Near the algebraically special (AS) frequency~\cite{Chandrasekhar:1984mgh,MaassenvandenBrink:2000iwh} the $n=8$ overtone splits into a multiplet that emerges from the NIA~\cite{Cook:2014cta}, with avoided crossings near EPs~\cite{Motohashi:2024fwt}, and an apparently infinite sequence of them~\cite{Kubota:2026hdv}. For Reissner--Nordstr\"om (RN) black holes, the gravitational $\ell=2$ and $3$ overtones have been followed from Schwarzschild to extremality, including their continuation across the NIA, together with their extremal frequencies and excitation factors~\cite{Chen:2026swp}, but the mechanism behind their crossings of the NIA has remained unknown. For KN black holes, no QNM on the adjacent Riemann sheet has been computed so far.

In this Letter, we formulate Leaver's continued-fraction method~\cite{Leaver:1985ax,Leaver:1990zz} for the separated KN equations. Unlike spectral methods and direct integration, it yields one root at a time to high precision, so that individual overtones can be followed far up the overtone sequence as the spin and the charge vary. Continued analytically across the NIA, it also reaches the adjacent Riemann sheet, where we obtain KN modes.

We apply this method to the gravitational-led  $\ell=2$ QNMs of RN black holes and their $m=2$ counterparts in KN spacetimes. For KN black holes, we also construct the Teukolsky--Starobinsky (TS) identity of the separated equations and derive its constant, which defines the AS frequency of KN black holes. We give the electromagnetic-led sector and the complete results in the companion paper~\cite{Kubota:2026kn}. We use $G=c=1$, the time dependence $e^{-i\omega t}$, $q=Q/M$, and $\varepsilon=1-(a^2+Q^2)/M^2$ ($=1-q^2$ in RN).

\textit{Setup.---}
We solve the separated radial equation of Ref.~\cite{Motohashi:2026wac} with Leaver's series~\cite{Leaver:1985ax} and the angular equation by an expansion in spin-weighted spherical harmonics, and summarize the methods in Sec.~\ref{sm:kneq} of the Supplemental Material. We obtain the QNMs for spin weight $s=-2$ by solving the equations for $s=+2$, because for $s=-2$ the continued fraction vanishes identically. The two spectra are identical by virtue of the TS identity derived below.  The continued fraction is defined on the physical sheet for $\operatorname{Re}\omega\ge0$, and we continue it analytically across the NIA, so that a root with $\operatorname{Re}\omega<0$ lies on the adjacent Riemann sheet. The overtone number $n$ is defined at the Schwarzschild limit, and each branch is tracked continuously as the charge and the spin vary. At $a=0$, the coupled system reduces to the gravitational-led and electromagnetic-led master equations of RN black holes, and here we report the former. The results agree with the data of Ref.~\cite{Dias:2015wqa} along $a=Q$ and with the modes tabulated in Ref.~\cite{Destounis:2026ljd} to absolute differences in $M\omega$ of $8\times10^{-13}$ and $3\times10^{-10}$, respectively.

\begin{figure*}[t]
    \includegraphics[width=\textwidth]{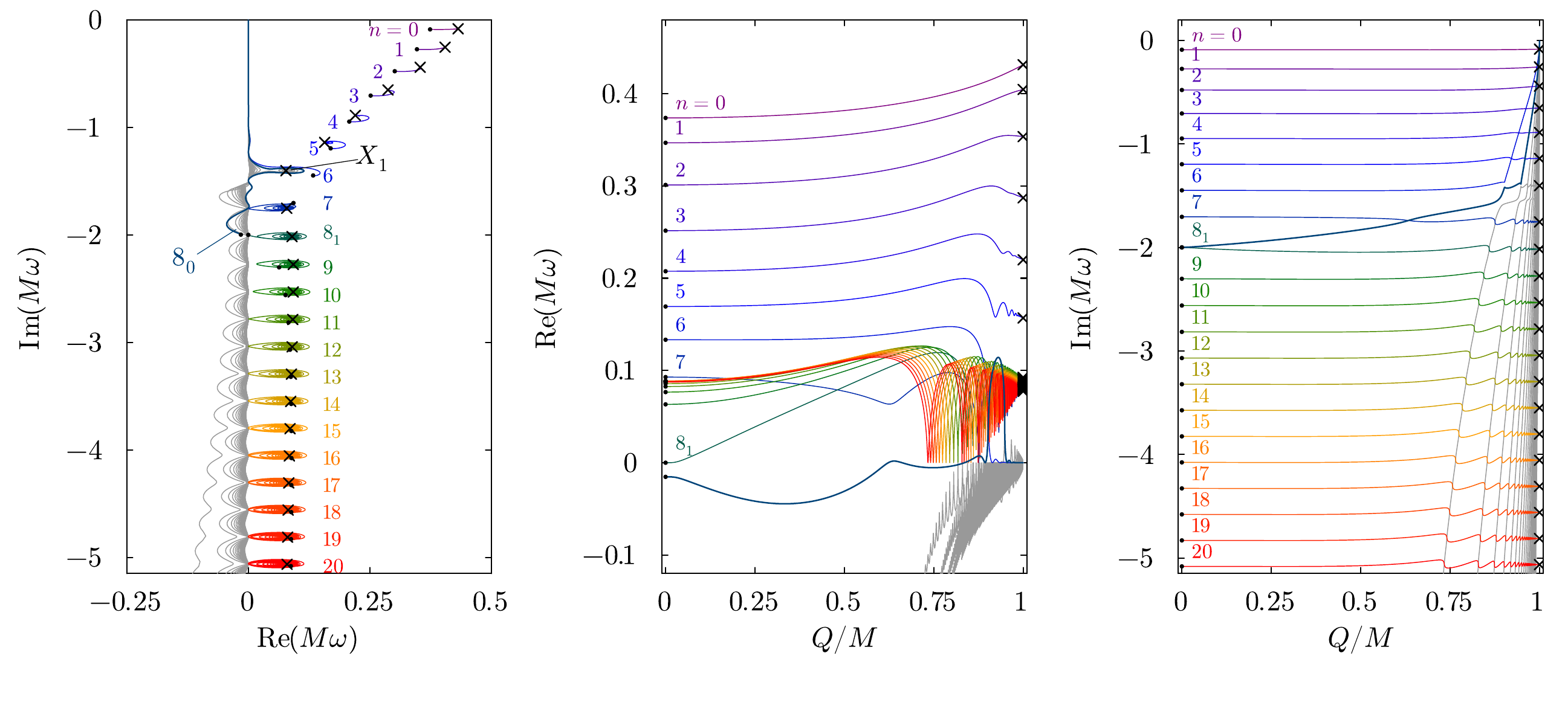}
    \caption{\label{fig:rnq} Gravitational-led $\ell=2$ QNMs of the RN black hole for $0\le q<1$. The left panel shows the trajectories in the complex $M\omega$ plane, while the middle and right panels show $\operatorname{Re}(M\omega)$ and $\operatorname{Im}(M\omega)$, respectively, as functions of $q$. Colored curves represent the overtones $n=0$--$20$ and the additional $8_0$ branch, which is assigned an intermediate color between those of $n=7$ and $n=8_1$ and drawn with a thicker line. Gray curves represent the modes $X_k$ emerging from the adjacent Riemann sheet, drawn below the overtones. They cross the NIA onto the physical sheet near $\operatorname{Im}(M\omega)\simeq-1.5$. The numbers indicate the overtone number $n$. Dots mark the Schwarzschild-limit frequencies, and crosses mark the extremal frequencies of the damped branches, with that of $X_1$ labeled in the left panel. Modes with $\operatorname{Re}(M\omega)<0$ lie on the adjacent Riemann sheet. See also the accompanying animation \href{https://zenodo.org/records/24999353/preview/fig1_rn_q.mp4?include_deleted=0}{here}.}
\end{figure*}

\textit{Unconventional modes of RN.---}
Before studying the KN spectrum, we first focus on the nonrotating RN case, which already exhibits a nontrivial and rich structure. We track the overtones $n\le50$ as $q$ varies from $0$ to $1-10^{-6}$ (Fig.~\ref{fig:rnq}). The figures show only $n\le20$ for clarity. Much higher RN overtones have been computed on the physical sheet, up to $n\sim10^5$ at selected charges below extremality~\cite{Berti:2003zu} and $n\sim10^3$ at extremality~\cite{Daghigh:2024wcl}. Two families of modes emerge on the adjacent Riemann sheet, which we refer to as unconventional modes. The first is a Schwarzschild-limit mode near, but distinct from, the AS frequency, $M\omega=-0.0153245-1.9984118i$~\cite{Leung:2003eq,Chen:2025sbz}. We label it $8_0$, as it is the Schwarzschild limit of the $8_0$ branch of the Kerr $n=8$ multiplet~\cite{Cook:2014cta,Kubota:2026hdv}. The overtone $n=8$ is the limit of the other branch, $8_1$, and we label it $n=8_1$. As $q$ increases, $8_0$ crosses the NIA three times, at $q=0.622868608$, $0.661437828$, and $0.835715385$, and then remains on the physical sheet, lying between the $n=6$ and $n=7$ overtones. The overtones and $8_0$ are the families $\hat n$ of Ref.~\cite{Chen:2026swp}, with $\hat n=8$ for $n=8_0$, $\hat n=9$ for $n=8_1$, and $\hat n=n+1$ for $n\ge9$, and the $40$ finite extremal frequencies given there for $\ell=2$ agree with ours to $7\times10^{-13}$ in $M\omega$.

The second family consists of modes, which we call $X_k$. As $Q$ increases, each mode emerges from $\operatorname{Im}(M\omega)\to-\infty$ on the adjacent Riemann sheet, just to the left of the NIA, rises above $\operatorname{Im}(M\omega)=-2$, and then crosses the NIA only once, at the AS frequency (further discussed below), onto the physical sheet. We number the $X_k$ in the order in which they rise above $\operatorname{Im}(M\omega)=-5$ as $q$ increases~\cite{Kubota:2026kn}. As $Q\to0$, they sink as $Q^{-4}$ and scale with the surface gravity $\kappa_-$ of the inner horizon, so that they have no Schwarzschild counterpart and do not appear among the families followed from Schwarzschild (cf.\ \cite{Chen:2026swp}. See Sec.~\ref{sm:smallq} for more details). Their damping rates become comparable to those of modes originating on the physical sheet, thereby changing the damping-rate ordering (Fig.~\ref{fig:rnq}, right). Consequently, the Schwarzschild overtone number no longer reflects the damping-rate hierarchy. For example, $X_1$ terminates at the damped extremal mode $M\omega^{X_1}_{\rm ext}=0.07738-1.40318i$, which ranks seventh in the damping-rate ordering and is reached by no Schwarzschild overtone. Thus, $X_1$ effectively replaces the original $n=6$ mode in the finite-damping spectrum, while the original $n=6$ mode, like $8_0$ and the other $X_k$, becomes zero-damped at extremality (for $n=6$ and $8_0$ see also Ref.~\cite{Chen:2026swp}). The modes that Andersson and Onozawa found near $n=6$ for nearly extreme RN black holes, which appeared multivalued and interrupted by gaps near the NIA~\cite{Andersson:1996xw}, belong to three branches, $n=6$, $8_0$, and $X_1$.

As the damped overtones approach their extremal frequencies $\omega_{\rm ext}$, which we compute directly on the extremal background~\cite{Onozawa:1995vu,Richartz:2015saa,Kubota:2026kn}, they wind around them along logarithmic spirals~\cite{Andersson:1996xw,Berti:2003zu,Motohashi:2024fwt} (Fig.~\ref{fig:rnq}, left). Along our numerical tracks, we find $\omega-\omega_{\rm ext}\simeq Ae^{-2\pi\omega_{\rm ext}/\kappa_+}$, with $A$ varying slowly and $\kappa_+$ the surface gravity of the outer horizon, given below. Each winding corresponds to the encounter with one Matsubara frequency, defined below.

\begin{figure}[t]
    \includegraphics[width=\columnwidth]{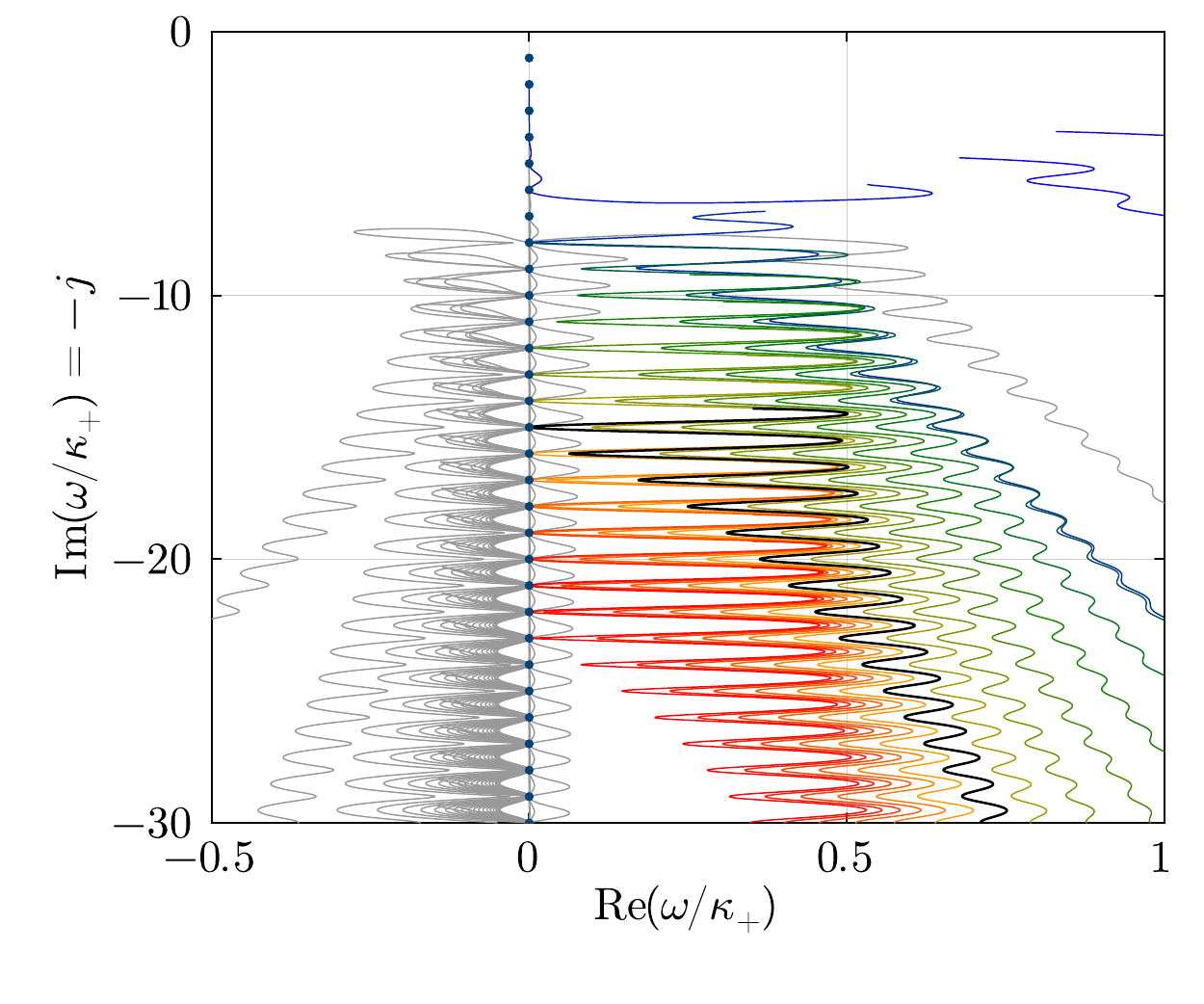}
    \caption{\label{fig:rncontact}Overtones $n=0$--$20$ of Fig.~\ref{fig:rnq} for $0\le q<1$ ($n=14$ in black), plotted in the plane of $\operatorname{Re}(\omega/\kappa_+)$ and $\operatorname{Im}(\omega/\kappa_+)$. The overtones $n\le3$ have $\operatorname{Re}(\omega/\kappa_+)>1$ and lie outside the frame. The Matsubara frequencies $\omega^{\rm MM}_j=-ij\kappa_+$ correspond to the fixed points $(0,-j)$ (navy dots, as in Fig.~\ref{fig:knas}). The overtones touch the NIA at these points, and they never cross into the adjacent Riemann sheet ($\operatorname{Re}\omega<0$). Gray curves represent the $X_k$ modes for $q<1$, which cross the NIA where the AS frequency coincides with a Matsubara frequency, $\omega_{\rm AS}=\omega^{\rm MM}_j$ [Eq.~\eqref{eq:ascross}]. See also the accompanying animation \href{https://zenodo.org/records/24999353/preview/fig2_rn_contact.mp4?include_deleted=0}{here}.}
\end{figure}

\textit{Contacts and crossings.---}
The QNMs encounter the NIA in two distinct ways, namely tangential contacts and crossings. All contacts and, with one exception, all crossings occur at the Matsubara frequencies
\begin{equation}
    \omega^{\rm MM}_j=-ij\kappa_+,\qquad j\ge1,
    \label{eq:hres}
\end{equation}
associated with the Hawking temperature $T_H=\kappa_+/(2\pi)$, where $\kappa_+=(r_+-r_-)/(2r_+^2)$ is the surface gravity and $r_\pm=M\pm\sqrt{M^2-Q^2}$.

The overtones $n=0$--$50$ never cross the NIA (Fig.~\ref{fig:rncontact} for $n\le20$), in agreement with Ref.~\cite{Chen:2026swp} for $n\le40$. For each overtone, we locate its closest approaches to the NIA by minimizing $|\operatorname{Re}\omega|$ with respect to $q$. Every closest approach occurs at a Matsubara frequency of Eq.~\eqref{eq:hres}, where $-\operatorname{Im}(\omega/\kappa_+)$ is found to be an integer to within $5\times10^{-3}$. The overtones with $n\le5$ never approach the NIA. Most of these closest approaches are avoided crossings with a mode on the adjacent Riemann sheet, to which we return in the discussion of EPs.

\begin{figure}[t]
    \includegraphics[width=\columnwidth]{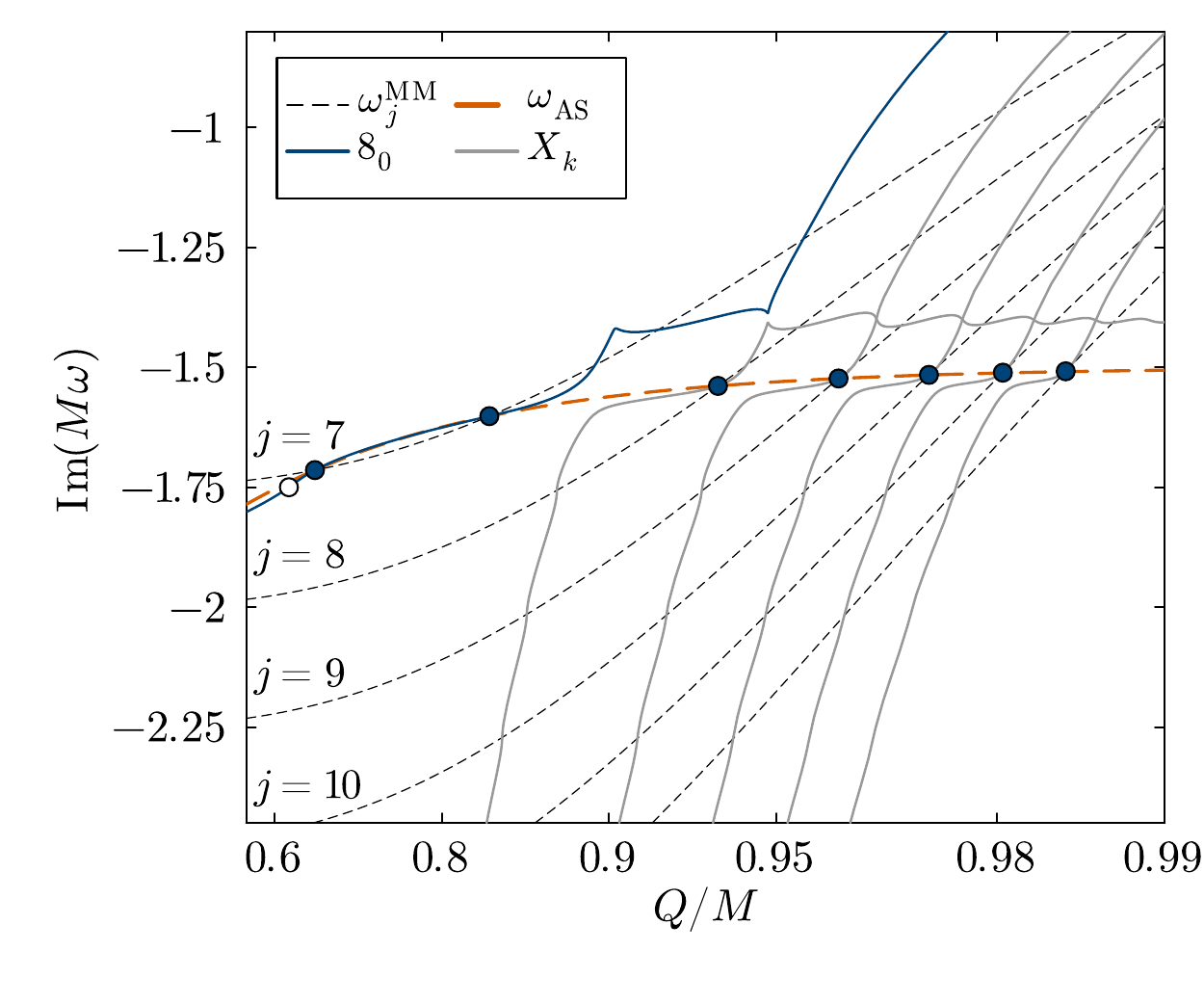}
    \caption{\label{fig:ascross}
    Crossings of the NIA by $8_0$ (colored as in Fig.~\ref{fig:rnq}) and $X_1$--$X_5$ (gray, from left to right along $\omega_{\rm AS}$), shown as $\operatorname{Im}(M\omega)$ versus $q$ on a scale logarithmic in $1-q$. The algebraically special (AS) frequency is shown as the orange dashed curve, and the Matsubara frequencies $\omega^{\rm MM}_j$ in black dashed curves. Filled circles mark crossings at which $\omega=\omega_{\rm AS}=\omega^{\rm MM}_j$, with colors matching those of the corresponding points in Fig.~\ref{fig:knas}. The open circle marks the first NIA crossing of $8_0$, which does not occur at the AS frequency.}
\end{figure}

With one exception discussed below, the crossings occur when the AS frequency~\cite{Chandrasekhar:1984mgh} $M\omega_{\rm AS}=-12i/(3+\sqrt{9+16q^2})$ coincides with a Matsubara frequency (Fig.~\ref{fig:ascross}). That is, a mode crosses the NIA only by passing through the common value of the two frequencies,
\begin{equation}
    \omega_{\rm AS}=\omega^{\rm MM}_j\quad\Longrightarrow\quad\omega_{\rm QNM}=\omega_{\rm AS}\ \bigl(=\omega^{\rm MM}_j\bigr) .
    \label{eq:ascross}
\end{equation}
Away from the crossings the modes depart from $\omega_{\rm AS}$. This generalizes a phenomenon known for Kerr. There the $n=8_1$ mode~\cite{Cook:2014cta}, which lies on the physical sheet for $a<0$, passes through $\omega_{\rm AS}=-2i/M$ at $a=0$ onto the adjacent Riemann sheet and reemerges onto the physical sheet at $a/M=0.0053$~\cite{MaassenvandenBrink:2000iwh,Leung:2003eq,Cook:2014cta,Kubota:2026hdv}. For $\ell=3$, where $M\omega_{\rm AS}=-60i/(3+\sqrt{9+40q^2})$, the overtones $\hat n=32$--$39$ are found to cross the NIA in Ref.~\cite{Chen:2026swp}, and each of the charge intervals that bracket these crossings there contains the charge at which $\omega_{\rm AS}=\omega^{\rm MM}_j$ with $j=\hat n$. Equation~\eqref{eq:ascross} thus appears to hold beyond $\ell=2$.

At $\omega_{\rm AS}$ the equation of spin weight $-2$ has a solution that is $e^{i\omega r_*}$ times a polynomial in $r$, with the tortoise coordinate $r_*$ (Sec.~\ref{sm:kneq}). We call it the AS solution. At $\omega_{\rm AS}=\omega^{\rm MM}_j$ it is regular at the future horizon and outgoing at infinity, and is therefore a QNM. We discuss it based on the equation of spin weight $-2$, in which the AS solution takes this simple form, although we solve the equation of spin weight $+2$ numerically. The QNMs of the two are common, as noted above. The horizon condition of a QNM is regularity at the future horizon. Normally the outgoing wave (i.e., the wave emerging from the black hole) $e^{-i\omega u}=e^{-i\omega v}(r-r_+)^{i\omega/\kappa_+}$, with $u=t-r_*$ and $v=t+r_*$, is singular there because of its non-integer power, and regularity selects the ingoing wave. At a Matsubara frequency, $\omega=-ij\kappa_+$ is an integer multiple of the surface gravity. The power then becomes $(r-r_+)^j$, and the outgoing wave is regular too. The ingoing wave mixes with the outgoing one at order $j$ and acquires a logarithm, so the outgoing wave is the only solution regular at the horizon. For it to be a QNM, it must also be outgoing at infinity. It must then leave the horizon and reach infinity without being reflected by the potential, i.e., be a total transmission mode from the left ($r_*\to-\infty$), a TTM$_L$~\cite{Chandrasekhar:1984mgh,Andersson:1994tt,Cook:2016ngj,Cook:2018ses,Cook:2022kbb,Chen:2026ane,Zhou:2025xdo}. At a generic Matsubara frequency this wave is reflected, and the mode is not a QNM. The situation changes at $\omega_{\rm AS}$, because the TS map constructed below degenerates and the AS solution exists. This solution is outgoing at infinity, a TTM$_L$ as at the AS frequency of Schwarzschild~\cite{Chandrasekhar:1985kt}, and since its expansion at infinity terminates, it satisfies the outgoing condition unambiguously even on the NIA. Hence, at $\omega_{\rm AS}=\omega^{\rm MM}_j$ the AS solution is regular at the future horizon and outgoing at infinity. It satisfies both QNM conditions. This is the same situation as the anomalous solutions of Kerr with $m=0$, which are both QNMs and TTM$_L$s~\cite{Cook:2016ngj}. The argument uses only the horizon exponents and the TS map, so it carries over to KN black holes with $\omega\to\omega-m\Omega_H$, where $\Omega_H$ is the angular velocity of the horizon.

The only exception to Eq.~\eqref{eq:ascross} is the first crossing of $8_0$, at $\operatorname{Im}(M\omega)=-7/4$. There the QNM is a terminating solution of a different kind. At the resonance $4iM\omega=7$ of the expansion at infinity, $e^{2i\omega r_*}\simeq e^{2i\omega r}r^{4iM\omega}$ becomes an integer power of $r$, just as $(r-r_+)^{i\omega/\kappa_+}$ does at the horizon when $\omega=\omega^{\rm MM}_j$ (Sec.~\ref{sm:axis}).

\begin{figure*}[t]
    \includegraphics[width=\textwidth]{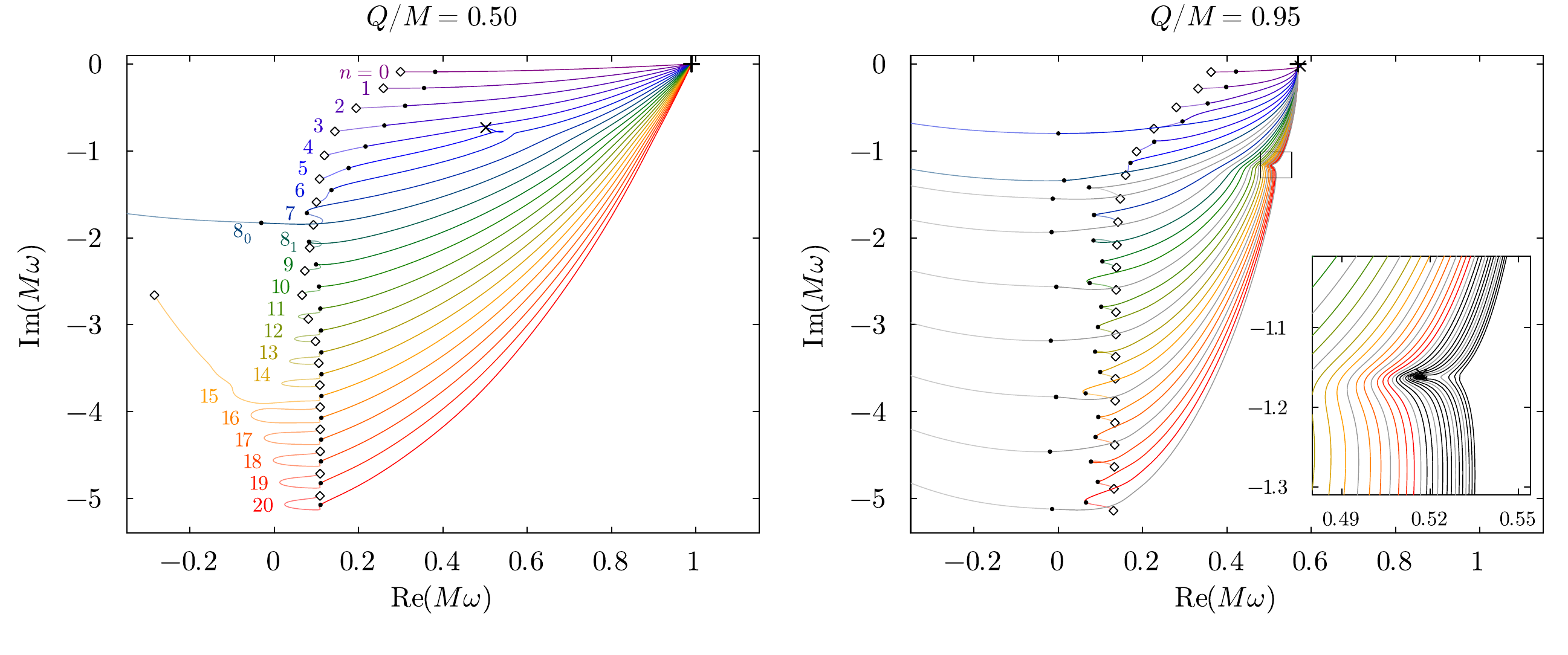}
    \caption{\label{fig:kntraj}Gravitational-led $(\ell,m)=(2,2)$ KN QNMs ($n=0$--$20$) at $Q/M=0.50$ (left) and $0.95$ (right), followed from $\varepsilon=1-q^2$ ($a=0$, dots) to $\varepsilon=10^{-6}$ for $a>0$ (full colors) and toward the extremal spin $-a_{\rm ext}=-(M^2-Q^2)^{1/2}$ for $a<0$ (lighter colors). Colors denote the branch at $a=0$ as in Fig.~\ref{fig:rnq}, and the numbers in the left panel label the branches. Crosses (open diamonds) mark the extremal frequencies of damped modes for $a>0$ ($a<0$), and the plus sign marks $m\Omega_H$ at extremality. The inset enlarges the neighborhood of the damped mode with $M\omega_{\rm ext}=0.5171-1.1587i$ at $Q/M=0.95$ (black frame), with the overtones $n=21$--$30$ added in black. We computed the overtones up to $n=50$ at these two charges and show only $n\le20$ in the main panels.  See also the accompanying animation \href{https://zenodo.org/records/24999353/preview/fig4_kn_traj.mp4?include_deleted=0}{here}. An additional animation showing the evolution of the QNM spectrum as the black-hole charge varies from $Q/M=0$ to $0.999$ is available \href{https://zenodo.org/records/24999353/preview/anim_kn_q.mp4?include_deleted=0}{here}.}
\end{figure*}

\textit{KN spectrum.---}
We follow the $(\ell,m)=(2,2)$ QNMs in spin on the grid $Q/M=0,0.001,\dots,0.999$ for both signs of $a$ (Fig.~\ref{fig:kntraj}). Branches that reach the NIA are continued onto the adjacent Riemann sheet. We assign the labels along a fixed path, first in $Q$ at $a=0$ and then in $a$ at fixed $Q$. Because of the hysteresis around EPs~\cite{Arcos:2026eis}, the labels depend on this path, and following the branches first in $a$ and then in $Q$ labels some of them differently. As in RN black holes, the order of the damping rates changes as the charge grows, and a branch that starts as a high overtone at $a=0$ can end with a smaller damping rate than a low one (Fig.~\ref{fig:kntraj}). Every branch ends either as a damped mode (DM), approaching a frequency $\omega_{\rm ext}$ of the extremal background with $|\omega-\omega_{\rm ext}|\propto\varepsilon$, or as a zero-damped mode (ZDM), \begin{equation} \omega\to m\Omega_H-i\kappa_+(n'+h)+\dots,\qquad |\omega-m\Omega_H|\propto\varepsilon^{1/2}, \label{eq:zdm} \end{equation} with $\Omega_H=a/(r_+^2+a^2)$, $\kappa_+=(r_+-r_-)/[2(r_+^2+a^2)]$, and the near-horizon weight $h$~\cite{Hod:2008se,Zimmerman:2015trm,Dias:2021yju}, computed on the exactly extremal background~\cite{Kubota:2026kn}. For $Q/M\le0.93$ we find that the branches ending as ZDMs fill the rungs $n'=0,1,2,\dots$ of this ladder without gaps or duplicates, and that this holds only when the $X_k$ are included. At $Q/M=0.73$, for example, the overtones $n=0$--$20$ supply $n'=0$--$20$, and $X_1$ supplies $n'=21$. The unconventional modes thus complete the zero-damped towers.

\textit{AS frequency of KN.---}
For Kerr black holes, the AS frequency is defined by the TS identities~\cite{Teukolsky:1974yv,Chandrasekhar:1985kt} between the equations of spin weight $\pm2$. No such identity has been known for the coupled perturbations of the KN metric, and we derive one with its TS constant. For the same $\omega$, $m$, and separation constant $\mu$, first-order differential operators $\mathcal L_\pm=p^1_\pm(r)\partial_r+p^0_\pm(r)$ with rational coefficients relate the radial functions $R_2$ and $R_{-2}$ of the two sectors, $\mathcal L_+R_2=\bar{\mathcal C}R_{-2}$ and $\mathcal L_-R_{-2}=\mathcal CR_2$ (Sec.~\ref{sm:ts}). They map solutions to solutions and are unique up to normalization. At $Q=0$ they are the Kerr TS operators $\Delta^2\mathcal D_0^{\dagger4}\Delta^2$ and $\mathcal D_0^4$ reduced with the Teukolsky equation, where $\Delta=r^2-2Mr+a^2+Q^2$ and $\mathcal D_0$, $\mathcal D_0^\dagger$ are the radial operators of Ref.~\cite{Chandrasekhar:1985kt} (Sec.~\ref{sm:ts}). Their composition $\mathcal L_-\mathcal L_+$ reduces, by the radial equation, to a constant, the TS constant $\mathcal C\bar{\mathcal C}$ (only this product is fixed, and its split depends on the relative normalization of $R_{\pm2}$),
\begin{align}
    \mathcal C\bar{\mathcal C}={}&\hat\lambda^2(\mu+2)^2+144M^2\omega^2\notag\\
    &-\tfrac43\hat\lambda\bigl(36+30\hat\lambda+12q^2\hat\lambda+12q^2\hat\lambda^2+q^4\hat\lambda^3\bigr)x\notag\\
    &+16\hat\lambda(1-q^2)(6+q^2\hat\lambda)\,y+48\bigl(3+6q^2\hat\lambda+q^4\hat\lambda^2\bigr)x^2\notag\\
    &-576q^2(1-q^2)\,xy-576q^4x^3,
    \label{eq:knts}
\end{align}
with $\hat\lambda=2\mu/(1+L_s)$, $L_s=\sqrt{1+4Q^2\mu/9M^2}$ [so that $\mu=\hat\lambda(1+q^2\hat\lambda/9)$], $\hat\omega=M\omega/(1-q^2)$, $x=(a^2/M^2)\hat\omega^2-(ma/M)\hat\omega$, and $y=(a^2/M^2)\hat\omega^2$. At $Q=0$ the constant~\eqref{eq:knts} reduces to the Kerr TS constant~\cite{Chandrasekhar:1985kt}, and at $a=0$ to $\hat\lambda^2(\mu+2)^2+144M^2\omega^2$, whose zero is the RN value above. We define the AS frequency of KN black holes as the root of $\mathcal C\bar{\mathcal C}=0$ solved with the angular equation. Since $\mathcal L_-\mathcal L_+=\mathcal C\bar{\mathcal C}$, both maps are invertible for $\mathcal C\bar{\mathcal C}\neq0$, which proves the isospectrality of $s=\pm2$ found numerically in Ref.~\cite{Destounis:2026ljd}, except possibly at the zeros of $\mathcal C\bar{\mathcal C}$ and the Matsubara frequencies. 

\begin{figure}[t]
    \includegraphics[width=\columnwidth]{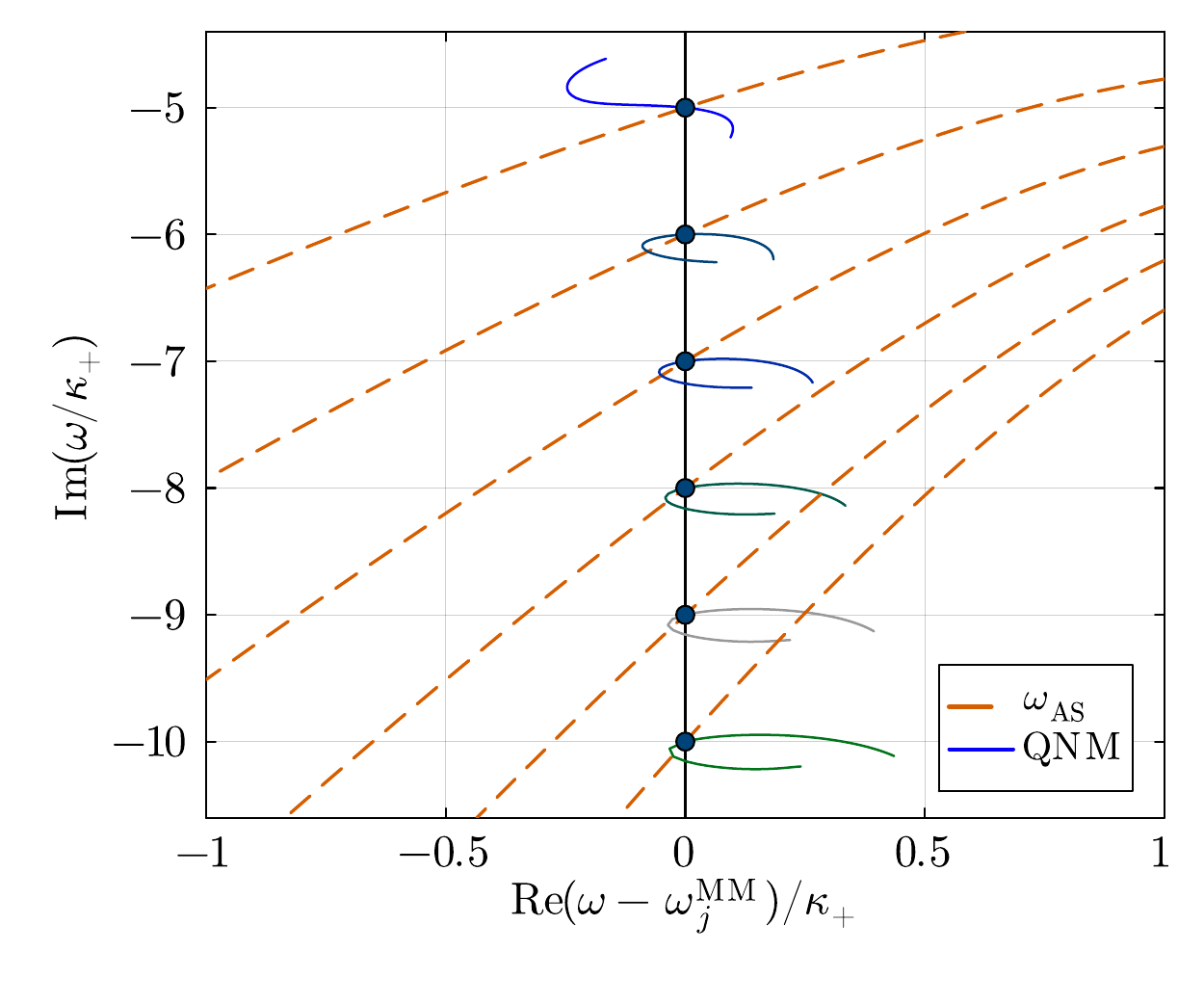}
    \caption{\label{fig:knas}QNMs passing through $\omega_{\rm AS}=\omega^{\rm MM}_j$ in KN black holes (colored as in Fig.~\ref{fig:rnq}, with $X_1$ in gray) and $\omega_{\rm AS}$ (orange dashed), followed in $a$ at fixed $Q=Q^{\rm AS}_j$ ($j=5$--$10$). The QNMs are shown only where $\operatorname{Im}(\omega/\kappa_+)$ is within $0.45$ of $-j$, around their passage through $\omega^{\rm MM}_j$. Since $\operatorname{Re}\omega^{\rm MM}_j=2\Omega_H$ for all $j$, $\omega^{\rm MM}_j$ is the fixed point $(0,-j)$ in this plane, as in Fig.~\ref{fig:rncontact}, and both pass through it at $a=a^{\rm AS}_j$ (filled circles, as in Fig.~\ref{fig:ascross}).}
\end{figure}

For a rotating black hole, the Matsubara frequencies are
\begin{equation}
    \omega^{\rm MM}_j=m\Omega_H-ij\kappa_+,\qquad j\ge1 .
    \label{eq:hresm}
\end{equation}
Without the symmetry $\omega\to-\omega^*$, the condition $\omega_{\rm AS}=\omega^{\rm MM}_j$ consists of two real equations, for the real and imaginary parts. For the $(\ell,m)=(2,2)$ mode of Kerr it holds at $a=0$, where $M\omega=-2i$, and nowhere else. In KN black holes both equations hold at isolated points $(a,Q)=(a^{\rm AS}_j,Q^{\rm AS}_j)$, one for each $j\ge5$. At fixed $Q=Q^{\rm AS}_j$, $\omega_{\rm AS}$ passes through $\omega^{\rm MM}_j$ as $a$ crosses $a^{\rm AS}_j$, and a QNM passes through the same point (Fig.~\ref{fig:knas}), so that Eq.~\eqref{eq:ascross} holds also here. For $j\le15$ the two are numerically found to agree there to $10^{-8}$. For example, $M\omega=0.64719-0.70459i$ at $(a^{\rm AS}_5,Q^{\rm AS}_5)/M=(0.76110,0.55756)$. The rule found for RN black holes thus holds at nonzero spin in the form appropriate to $m\neq0$.

\textit{Exceptional points.---}
An EP is a point in parameter space where two QNM frequencies and their mode functions coalesce. For RN black holes, two frequencies near an EP behave as $\omega-\omega_{\rm EP}\propto\pm(Q-Q_{\rm EP})^{1/2}$, so that they are exchanged when $Q$ encircles $Q_{\rm EP}$ (monodromy). If the EP lies at a complex charge close to the real axis, the two branches at real charge approach each other without meeting and then separate, which is an avoided crossing.

Most of the closest approaches of an RN overtone to the NIA are avoided crossings, in which the overtone repels a mode rising along the NIA on the adjacent Riemann sheet, leaving a small step in $\operatorname{Im}\omega$ (in the right panel of Fig.~\ref{fig:rnq}, where a colored curve meets a gray one and drops sharply), the trace of an EP at a nearby complex charge. Whenever a closest approach has a partner on the adjacent Riemann sheet within $\sim0.3\kappa_+$, the pair has an EP at complex charge with $\operatorname{Im}\omega_{\rm EP}=\operatorname{Im}\omega^{\rm MM}_j$ for the $j$ of the closest approach. Solving $H=\partial_\omega H=0$ for the QNM condition $H(\omega;q)=0$ continued across the NIA (Sec.~\ref{sm:cut}), we located the EPs of $X_1$, $X_2$, $X_3$ with $n=8_1$, $14$, $18$ at $Q_{\rm EP}/M=0.859347-0.000073i$, $0.868284-0.000020i$, $0.884153-0.000009i$, and of $8_0$ with $n=6$ at $0.902380+0.000778i$. We confirmed each by monodromy, and no pair of branches coalesces at real charge.

At the real charge of the closest approach one of the two roots lies at $\omega^{\rm MM}_j$, which is then a QNM frequency. If the overtone touches the NIA, this root is the overtone. Otherwise it is the partner on the NIA, and the overtone is the other root~\cite{Kubota:2026kn}. Since the $X_k$ form an infinite sequence and every overtone they pass has such a closest approach, the sequence of EPs appears to continue indefinitely toward extremality. Where two $\ell=3$ overtones approach each other, the excitation factors are resonantly enhanced~\cite{Chen:2026swp}.

In KN black holes, unlike RN, EPs occur at real spin and charge. Because two branches are exchanged around an EP, the end type of a branch, ZDM or DM, can change between neighboring charges only across such an EP (Sec.~\ref{sm:endtype}). We test this by tracking the branches in $a$ at charges spaced by $\Delta Q/M=0.001$ and comparing neighboring charges. The end type of $n=0$ changes from ZDM to DM between $Q/M=0.952$ and $0.953$, that of $n=1$ between $0.972$ and $0.973$, and that of $n=2$ between $0.983$ and $0.984$, besides the changes of $n=1$ and $2$ near $Q/M=0.95$ described below. The first two intervals contain the EPs of $\{0,1\}$ at $Q_{\rm EP}/M=0.95236$ and of $\{1,2\}$ [$\{1,2\}^{(2)}$ in Ref.~\cite{Zhao:2026nce}] at $0.97298$~\cite{Arcos:2026eis,Zhao:2026nce}, which we confirmed independently~\cite{Kubota:2026kn}. No EP of Refs.~\cite{Arcos:2026eis,Zhao:2026nce} lies in the third, but solving for the double root at real $a$ and $Q$, we find a new EP there, at $(a_{\rm EP},Q_{\rm EP})/M=(0.17174,0.98313)$ with $M\omega=0.37277-0.37349i$, where $n=2$ coalesces with $n=4$~\cite{Kubota:2026kn}. Every change of the end type thus occurs across an EP.

Near $Q/M=0.95$, EPs hand the weakly damped DM from branch to branch. The DM is carried by $n=2$ at $Q/M=0.950$, by $n=1$ at $0.951$ and $0.952$, and by $n=0$ from $0.953$ on, while the DM frequency itself moves continuously. The handover from $n=1$ to $n=0$ occurs across the EP at $Q_{\rm EP}/M=0.95236$, and that from $n=2$ to $n=1$ across an EP of these two overtones at $Q_{\rm EP}/M=0.95073$, which was found by Zhao and Zi~\cite{Zhao:2026nce} and which we also located~\cite{Kubota:2026kn}. The latter belongs to one of the seven sequences of EPs of $\{n,n+1\}$ in Ref.~\cite{Zhao:2026nce} that approach extremality. For all 31 members of these sequences, $(\operatorname{Re}\omega-m\Omega_H)/\kappa_+=1.3$--$3.4$ and $-\operatorname{Im}(\omega/\kappa_+)$ grows by $0.98$--$1.00$ (consistent with $1$) from pair to pair. These EPs are therefore coalescences on the zero-damped tower~\eqref{eq:zdm}, and they approach extremality because its rung spacing $\kappa_+\propto\varepsilon^{1/2}$ must shrink as $n$ grows ($\varepsilon_{\rm EP}\propto n^{-2}$, with $\varepsilon_{\rm EP}$ the value of $\varepsilon$ at the EP).

Besides coalescing at EPs, the KN overtones also undergo avoided crossings. At $Q/M=0.95$, a strongly damped root, which $n=27$ carries to the extremal frequency $M\omega_{\rm ext}=0.5171-1.1587i$, passes from branch to branch through a sequence of avoided crossings as $a$ grows, and these deflect the overtones in the right panel of Fig.~\ref{fig:kntraj} (inset). Avoided crossings between families of KN QNMs, called eigenvalue repulsions, have been found with the coupled equations~\cite{Dias:2021yju,Dias:2022oqm} and for a scalar field~\cite{Davey:2023fin}. Such a succession of avoided crossings between neighboring overtones is known for the $(\ell,m)=(3,1)$ QNMs of rapidly rotating Kerr black holes~\cite{Motohashi:2024fwt}. Each avoided crossing reflects a nearby EP and resonantly enhances the excitation factors of the two overtones, and we expect the same of the avoided crossings found here.

\textit{Conclusion.---}
The unconventional modes on the adjacent Riemann sheet complete the zero-damped towers, and in RN black holes their encounters with the overtones are avoided crossings that reflect EPs at complex charge, which accumulate toward extremality. The Matsubara frequencies of the Hawking temperature organize the gravitational-led QNM spectrum of RN and KN black holes, including the adjacent Riemann sheet. In RN black holes, the modes touch the NIA only at Matsubara frequencies and, with one exception, cross it where a Matsubara frequency coincides with the AS frequency. In KN black holes, with the AS frequency defined by the TS constant~\eqref{eq:knts}, a QNM passes through each point where the AS and Matsubara frequencies coincide, away from the NIA for $m\neq0$. Together, these results establish that the infinite unconventional modes are essential ingredients of the QNM spectrum, garnished with the interplay between Matsubara and algebraically special frequencies.

\textit{Acknowledgments.---} This work was supported in part by JSPS KAKENHI Grant No.~JP26K07062 (K.K.), No.~JP22K03639 (H.M.) and No.~JP26K21813 (H.M.).
Large language models, including Claude and ChatGPT, were used to assist with literature review, coding, and text refinement, with all outputs carefully reviewed by the authors.

\textit{Data availability.}---Animations of the QNM trajectories are available at Ref.~\cite{kubota_2026_24999353}.

% \clearpage
%%%%%%%%%%%%%%%%%%%%%%%%%%%%%%%%%%%%%%%%%%%%%%%%%%%
% Supplemental Material (methods)
%%%%%%%%%%%%%%%%%%%%%%%%%%%%%%%%%%%%%%%%%%%%%%%%%%%
\setcounter{secnumdepth}{1}   % the prl style does not number sections; number them S1, S2, ...
\setcounter{equation}{0}
\renewcommand{\theequation}{S\arabic{equation}}
\renewcommand{\thesection}{S\arabic{section}}
\setcounter{figure}{0}
\renewcommand{\thefigure}{S\arabic{figure}}
\begin{center}\textbf{\large Supplemental Material}\end{center}

%%%%%%%%%%%%%%%%%%%%%%%%%%%%%%%%%%%%%%%%%%%%%%%%%%%
\section{Quasinormal modes of Kerr--Newman black holes with the continued fraction method}\label{sm:kneq}
%%%%%%%%%%%%%%%%%%%%%%%%%%%%%%%%%%%%%%%%%%%%%%%%%%%
We summarize here how the QNMs of this Letter are computed. Details and the electromagnetic-led sector are given in the companion paper~\cite{Kubota:2026kn}. We solve the equations of spin weight $s=+2$, because for $s=-2$ the continued fraction vanishes identically (see below), and the QNMs of the two spin weights coincide by the TS identity of Sec.~\ref{sm:ts}.

In Boyer--Lindquist coordinates the KN metric is~\cite{Newman:1965my}
\begin{align}
    \mathrm ds^2={}&-\frac{\Delta-a^2\sin^2\theta}{\varrho^2}\,\mathrm dt^2\notag\\
    &-\frac{2a\sin^2\theta\,(r^2+a^2-\Delta)}{\varrho^2}\,\mathrm dt\,\mathrm d\phi\notag\\
    &+\frac{(r^2+a^2)^2-\Delta a^2\sin^2\theta}{\varrho^2}\,\sin^2\theta\,\mathrm d\phi^2\notag\\
    &+\frac{\varrho^2}{\Delta}\,\mathrm dr^2+\varrho^2\,\mathrm d\theta^2,
    \label{eq:knmetric}
\end{align}
with $\varrho^2=r^2+a^2\cos^2\theta$, where $Q$ is the charge. The horizons lie at $r_\pm=M\pm\sqrt{M^2-a^2-Q^2}$, so that $\Delta=(r-r_+)(r-r_-)$, and the tortoise coordinate obeys $\mathrm dr_*/\mathrm dr=(r^2+a^2)/\Delta$.

We use the charge-regular form of the separation~\cite{Motohashi:2026wac} with $s=2$ and $\sigma=\operatorname{sgn}s=+1$. The angular separation constant $A_s$ enters through
\begin{align}
    \lambda&=A_s+a^2\omega^2-2ma\omega,\\
    \mu&=\lambda+2s,\\
    L_s&=\sqrt{1+\frac{4Q^2\mu}{9M^2}},
\end{align}
with the branch of $L_s$ continuous in $\mu$ and $L_s\to1$ as $Q\to0$.

With $w=\Delta^2R/E$ and $E'/E=-iK/\Delta$, the radial function $R$ obeys the first-order system~\cite{Motohashi:2026wac}
\begin{align}
    M\partial_rw &= F_Q\,w^\flat,\\
    \Delta\partial_rw^\flat+B_Qw^\flat &=MG_Q\,w,
    \label{eq:firstorder}
\end{align}
with
\begin{align}
    F_Q&=\frac{1+L_s}{2}+\frac{2i\sigma\omega Q^2(Mr-Q^2)}{3M(M^2-Q^2)},\notag\\
    G_Q&=\hat\lambda-\frac{6i\sigma\omega M(Mr-Q^2)}{M^2-Q^2},\\
    \hat\lambda&=\frac{2\mu}{1+L_s},\notag\\
    B_Q&=\tfrac12(1-3\sigma)\Delta'-2iK,\notag\\
    K&=\omega(r^2+a^2)-am+\frac{2\omega Q^2}{M^2-Q^2}\Delta,
\end{align}
which are regular as $Q\to0$.

Eliminating $w^\flat$ from Eq.~\eqref{eq:firstorder} gives the radial equation
\begin{equation}
    A_2R''+A_1R'+A_0R=0
    \label{eq:radial}
\end{equation}
with
\begin{align}
A_0=&{}B_r\Bigl\{K^2-is\Delta'K+\Delta\Bigl[4is\omega r-\lambda\notag\\
    &-\frac{\omega Q^2}{M^2-Q^2}\Bigl(\frac{4\omega(Mr-Q^2)^2}{M^2-Q^2}-i(2s+1)\Delta'\Bigr)\Bigr]\Bigr\}\notag\\
    &-4i\omega Q^2\Delta\bigl[2s(r-M)+iK\bigr],\notag\\
    A_1=&B_r(s+1)\Delta\Delta'-4i\omega Q^2\Delta^2,\\
    A_2={}&B_r\Delta^2,\\
    A_0={}&B_r\Bigl\{K^2-is\Delta'K+\Delta\Bigl[4is\omega r-\lambda\notag\\
    &-\frac{\omega Q^2}{M^2-Q^2}\Bigl(\frac{4\omega(Mr-Q^2)^2}{M^2-Q^2}-i(2s+1)\Delta'\Bigr)\Bigr]\Bigr\}\notag\\
    &-4i\omega Q^2\Delta\bigl[2s(r-M)+iK\bigr],\\
    B_r={}&6(M^2-Q^2)F_Q\notag\\
    ={}&3(M^2-Q^2)(1+L_s)+4i\omega Q^2\Bigl(r-\frac{Q^2}{M}\Bigr).
\end{align}
The zero of $B_r$ ($F_Q=0$) is an apparent singularity.

The angular equation for $S(\chi)$, $\chi=\cos\theta$, likewise has an apparent singularity at the zero of $B_\theta=3(M^2-Q^2)(1+L_s)+4a\omega Q^2\chi$. After multiplication by $B_\theta$, it reads
\begin{align}
    &B_\theta\bigl[\mathcal O_s+a^2\omega^2\chi^2-(2a\omega s+k_2)\chi+A_s-k_1\bigr]S\notag\\
    &+4a\omega Q^2\Bigl[\sin\theta\,\partial_\theta+m+s\chi\notag\\
    &\qquad-\frac{a\omega(M^2+Q^2)}{M^2-Q^2}(1-\chi^2)\Bigr]S=0,
    \label{eq:angular}
\end{align}
where $\mathcal O_s=(\sin\theta)^{-1}\partial_\theta(\sin\theta\,\partial_\theta)-(m+s\chi)^2/(1-\chi^2)+s$ has the spin-weighted spherical harmonics as eigenfunctions, $\mathcal O_s\,{}_sY_{\ell m}=-[\ell(\ell+1)-s(s+1)]\,{}_sY_{\ell m}$, and
\begin{align}
    k_1&=\frac{2a\omega Q^2}{M^2-Q^2}\Bigl(\frac{2a\omega M^2}{M^2-Q^2}-2m\Bigr),\notag\\
    k_2&=\frac{2a\omega Q^2}{M^2-Q^2}.
\end{align}
At $Q=0$, the equations reduce to the Teukolsky equations of spin weight $2$.

%%%%%%%%%%%%%%%%%%%%%%%%%%%%%%%%%%%%%%%%%%%%%%%%%%%
\subsection{Radial condition of Kerr--Newman}\label{sm:knrad}
%%%%%%%%%%%%%%%%%%%%%%%%%%%%%%%%%%%%%%%%%%%%%%%%%%%
With $u=(r-r_+)/(r-r_-)$, which maps the horizon to $u=0$ and infinity to $u=1$, we write~\cite{Leaver:1985ax,Leaver:1990zz}
\begin{align}
    &R=(r-r_+)^{\eta_+}(r-r_-)^{\eta_-}e^{i\omega r}\sum_{n\ge0}a_nu^n,\notag\\
    &\eta_+=-s-\frac{i(\omega-m\Omega_H)}{2\kappa_+},\notag\\
    &\eta_-=2iM\omega-s+\frac{i(\omega-m\Omega_H)}{2\kappa_+},
    \label{eq:knansatz}
\end{align}
where $\eta_+$ is the ingoing exponent at $r_+$, $R\sim\Delta^{-s}e^{-i(\omega-m\Omega_H)r_*}$, and $\eta_++\eta_-$ gives $R\sim r^{-2s}e^{i\omega r_*}$ at infinity (for $Q=0$, $\eta_-$ and this exponent are lowered by one, as in Kerr). For $Q\ne0$ the factor $B_r$ adds one term to the recurrence, $\alpha_na_{n+1}+\beta_na_n+\gamma_na_{n-1}+\delta_na_{n-2}=0$, whose coefficients are, up to a common factor,
\begin{align}
    \alpha_n={}&B_+(n+1)(n+1+2\eta_++s),\notag\\
    \beta_n={}&-(2B_++B_-)n^2+\bigl[B_+(4i\omega r_+-4\eta_+-2s-5)\notag\\
    &-B_-(2\eta_++s-1)\bigr]n+B_+C_+\notag\\
    &-B_-(2\eta_++s)(s-2),\notag\\
    \gamma_n={}&(B_++2B_-)n^2+\bigl[B_+(2\eta_++s+3-4iM\omega)\notag\\
    &+B_-(4\eta_++2s-1-4i\omega r_+)\bigr]n\notag\\
    &+B_+D_++B_-C_-,\notag\\
    \delta_n={}&-B_-(n-s-4iM\omega)(n+2\eta_++2s),
    \label{eq:cexplicit}
\end{align}
with $B_\pm=B_r(r_\pm)$, $\Upsilon=M^2\omega(r_+-r_-)/(M^2-Q^2)$, and
\begin{align}
    D_+={}&-4iM\omega(2\eta_++3s)-4\eta_+ s+6\eta_+-5s^2+6s+2,\notag\\
    C_+={}&-\lambda+4\omega^2[M(r_+-r_-)-Q^2]+8iM\omega(\eta_++s)\notag\\
    &+2i\omega[M+(2-s)(r_+-r_-)]\notag\\
    &+4\eta_+ s-8\eta_++2s^2-5s-2-\Upsilon^2\notag\\
    &+i\Upsilon[4\eta_++6s-3+i\omega(4M-r_++r_-)],\notag\\
    C_-={}&\lambda-4\omega^2[M(r_+-r_-)-Q^2]-4iM\omega(2\eta_++s)\notag\\
    &-2i\omega(M-r_++r_-)\notag\\
    &-4\eta_++2s^2-4s-1+\Upsilon^2\notag\\
    &-i\Upsilon[4\eta_++2s+3+i\omega(4M-r_++r_-)].
\end{align}
These follow from writing the radial operator of Eq.~\eqref{eq:radial} as $B_r\mathcal T-B_r'\Delta\,\mathcal U$, with $\mathcal T$ the operator of Teukolsky type multiplying $B_r$ and $\mathcal U=\Delta\partial_r+s\Delta'+iK$, and using $(1-u)B_r=B_+-B_-u$. For $Q=0$ the recurrence has three terms, as in Leaver's treatment of Kerr~\cite{Leaver:1985ax}.

Gaussian elimination, $\tilde\beta_n=\beta_n-\delta_n\tilde\alpha_{n-1}/\tilde\gamma_{n-1}$ and $\tilde\gamma_n=\gamma_n-\delta_n\tilde\beta_{n-1}/\tilde\gamma_{n-1}$ for $n\ge2$, with $\tilde\alpha_n=\alpha_n$ and with $\tilde\beta_n=\beta_n$ and $\tilde\gamma_n=\gamma_n$ for $n<2$, reduces the recurrence to three terms. The outgoing condition at infinity selects the minimal solution, whose ratio $\mathcal R_n=a_{n+1}/a_n$ obeys $\mathcal R_n=-\tilde\gamma_{n+1}/(\tilde\beta_{n+1}+\tilde\alpha_{n+1}\mathcal R_{n+1})$. Matching it at row $k$ to the finite fraction from the horizon, $\Phi_0=0$, $\Phi_j=\tilde\alpha_{j-1}\tilde\gamma_j/(\tilde\beta_{j-1}-\Phi_{j-1})$, gives the QNM condition with inversion index $k$,
\begin{equation}
    \mathcal F_k(\omega)=\tilde\beta_k-\Phi_k-
    \cfrac{\tilde\alpha_k\tilde\gamma_{k+1}}{\tilde\beta_{k+1}-
    \cfrac{\tilde\alpha_{k+1}\tilde\gamma_{k+2}}{\tilde\beta_{k+2}-\cdots}}=0 .
    \label{eq:Fk}
\end{equation}
All $\mathcal F_k$ have the same QNMs, and the overtones are labeled by continuity from the Schwarzschild roots. With $A_s$ from the angular condition (see below), $\mathcal F_k(\omega,A_s)=0$ is the radial condition, and it is continued across the NIA as described below. The fraction is started at depth $n_{\max}$ from the large-$n$ expansion~\cite{Nollert:1993zz}
\begin{equation}
    \mathcal R_n=1+\frac{C_1}{n^{1/2}}+\frac{C_2}{n}+\cdots,\qquad C_1=\mp\sqrt{-2i\omega(r_+-r_-)},
    \label{eq:tail}
\end{equation}
whose $C_2$ and higher coefficients follow order by order from the original recurrence. The minimal solution behaves as $a_n\sim e^{2C_1\sqrt n}$, so the physical sheet takes $\operatorname{Re}C_1<0$ (principal square root, upper sign).

The apparent singularity lies at
\begin{equation}
    u_F=\frac{r_F-r_+}{r_F-r_-},\qquad r_F=\frac{Q^2}{M}+\frac{3i(M^2-Q^2)(1+L_s)}{4\omega Q^2}.
\end{equation}
For $\sigma=+1$ and $\operatorname{Im}\omega<0$ it lies outside the unit disk, but approaches it as $Q\to0$, $|u_F|-1\simeq-2(r_+-r_-)Q^2\operatorname{Im}\omega/(3M^2)$, slowing the convergence. For $\sigma=-1$, as for the equation of spin weight $-2$, $u_F$ lies inside the unit disk unless $Q$ is close to $M$, up to $q\simeq0.955$ for the RN fundamental mode. The recurrence then has a third solution $a_n\sim u_F^{-n}$ that dominates, and the continued fraction vanishes identically. This is the reason that we compute with $s=2$.

%%%%%%%%%%%%%%%%%%%%%%%%%%%%%%%%%%%%%%%%%%%%%%%%%%%
\subsection{Angular condition}\label{sm:ang}
%%%%%%%%%%%%%%%%%%%%%%%%%%%%%%%%%%%%%%%%%%%%%%%%%%%
Following Ref.~\cite{Cook:2014cta} for Kerr, we expand the angular function $S=\sum_\ell s_\ell\,{}_sY_{\ell m}$ in the spin-weighted spherical harmonics with $\max(|m|,|s|)\le\ell\le\ell_{\max}=30$. The basis is regular at both poles, and since Eq.~\eqref{eq:angular} is multiplied by $B_\theta$, its coefficients are polynomials in $\chi$ and the expansion never involves the apparent singularity $B_\theta=0$. The operator $\mathcal O_s$ is diagonal in this basis, and the matrix elements of $\chi$, $\chi^2$, $\chi^3$, and $\sin\theta\,\partial_\theta$ do not depend on $\omega$, $a$, or $Q$ and are computed exactly by Gauss--Legendre quadrature. Equation~\eqref{eq:angular} thus becomes a banded linear system $\mathbb M\boldsymbol s=0$. Unlike in Kerr, $A_s$ enters $\mathbb M$ not only on the diagonal but also through $L_s$ in $B_\theta$, so this is not an eigenvalue problem. A nontrivial $\boldsymbol s$ exists only if $\det\mathbb M=0$, but $\det\mathbb M$ vanishes at the separation constants of every $\ell$, and its magnitude changes by many orders with $(\omega,A_s)$. To follow one mode, we therefore reduce the system to a single equation for the target $\ell$. We eliminate all coefficients except $s_\ell$ of the target $\ell$, where the corresponding row and column of $\mathbb M$ are denoted by $\star$ and the others by $o$, and require the remaining scalar coefficient, which is the Schur complement of $\mathbb M_{oo}$ in $\mathbb M$, divided by the constant part $b_0=3(M^2-Q^2)(1+L_s)$ of $B_\theta$, to vanish,
\begin{equation}
    \mathcal G(\omega,A_s)=\bigl(\mathbb M_{\star\star}-\mathbb M_{\star o}\mathbb M_{oo}^{-1}\mathbb M_{o\star}\bigr)/b_0=0 .
\end{equation}
Since $\det\mathbb M=b_0\,\mathcal G\det\mathbb M_{oo}$, this is equivalent to $\det\mathbb M=0$. At $a\omega=0$, where $\mathbb M$ is diagonal, $\mathcal G=A_s-\ell(\ell+1)+s(s+1)$, so this condition selects the branch that continues the target $\ell$. We solve $\mathcal G=0$ together with the radial condition $\mathcal F_k=0$ for $(\omega,A_s)$ by a damped Newton iteration with a Jacobian from forward differences.

%%%%%%%%%%%%%%%%%%%%%%%%%%%%%%%%%%%%%%%%%%%%%%%%%%%
\subsection{Branch cut and the adjacent Riemann sheet}\label{sm:cut}
%%%%%%%%%%%%%%%%%%%%%%%%%%%%%%%%%%%%%%%%%%%%%%%%%%%
The cut enters only through the choice of $C_1$ in Eq.~\eqref{eq:tail}. Since $-2i\omega(r_+-r_-)<0$ exactly on the NIA, the decaying root jumps there from $+i|C_1|$ to $-i|C_1|$. Following $C_1$ continuously across the NIA selects the other root for $\operatorname{Re}\omega<0$, so we solve
\begin{equation}
    H(\omega)=
    \begin{cases}
        \mathcal F_k(\omega;\ \operatorname{Re}C_1<0), & \operatorname{Re}\omega\ge0,\\
        \mathcal F_k(\omega;\ \operatorname{Re}C_1>0), & \operatorname{Re}\omega<0,
    \end{cases}
    \label{eq:H}
\end{equation}
the condition of the physical sheet continued across the NIA. $H$ is continuous across the axis, and a root with $\operatorname{Re}\omega<0$ lies on the adjacent Riemann sheet. In the actual computations, $H$ in the near-axis region $|\operatorname{Re}\omega|\le10^{-13}|\omega|$ is evaluated at $\operatorname{Re}\omega=10^{-12}|\omega|$. On the adjacent Riemann sheet the desired solution grows with $n$, and the backward recursion amplifies the error of the tail by $\exp(4|\operatorname{Re}C_1|\sqrt{n_{\max}})$, so we keep $n_{\max}$ small and require the root to be unchanged when $n_{\max}$ is doubled. This reproduces the unconventional Schwarzschild mode, $M\omega=-0.0153245047607925-1.99841184185869i$~\cite{Chen:2025sbz}, to $3\times10^{-13}$, and the emergence of the Kerr $n=8$ multiplet from the NIA~\cite{Cook:2014cta}.

%%%%%%%%%%%%%%%%%%%%%%%%%%%%%%%%%%%%%%%%%%%%%%%%%%%
\section{Reissner--Nordstr\"om case}\label{sm:rn}
%%%%%%%%%%%%%%%%%%%%%%%%%%%%%%%%%%%%%%%%%%%%%%%%%%%
For convenience, we give the relevant expressions specialized to RN black holes. The RN metric is given by
\begin{align}
    &\mathrm ds^2=-f\,\mathrm dt^2+\frac{\mathrm dr^2}{f}+r^2\bigl(\mathrm d\theta^2+\sin^2\theta\,\mathrm d\phi^2\bigr),\notag\\
    &f=\frac{\Delta}{r^2}=1-\frac{2M}{r}+\frac{Q^2}{r^2},
    \label{eq:rnmetric}
\end{align}
with $\mathrm dr_*/\mathrm dr=r^2/\Delta$. In both KN and RN black holes the extremal limit is $\varepsilon=0$, where $r_+=r_-$ and $\kappa_+=0$.

For the gravitational-led sector we use the axial master variable, which obeys
\begin{align}
    &\frac{\mathrm d^2\Psi}{\mathrm dr_*^2}+\bigl[\omega^2-V(r)\bigr]\Psi=0,\qquad
    \frac{\mathrm dr_*}{\mathrm dr}=\frac{r^2}{\Delta},\\
    &V=\frac{\Delta}{r^2}\Bigl[\frac{\ell(\ell+1)}{r^2}-\frac{\tilde q_2}{r^3}+\frac{4Q^2}{r^4}\Bigr],\notag\\
    &\tilde q_2=3M+\sqrt{9M^2+4Q^2(\ell-1)(\ell+2)},\notag
\end{align}
with $\Psi\sim e^{-i\omega r_*}$ at the horizon and $e^{+i\omega r_*}$ at infinity. With $u$ as in Sec.~\ref{sm:knrad}, we write~\cite{Leaver:1990zz}
\begin{equation}
    \Psi=\frac{2M}{r}\,e^{i\omega r}\Bigl(\frac{r-r_-}{2M}\Bigr)^{1+2iM\omega}u^{\,b}\sum_{n\ge0}a_nu^n,
    \label{eq:rnansatz}
\end{equation}
with $b=-i\omega/(2\kappa_+)$. The coefficients obey the four-term recurrence
$\alpha_na_{n+1}+\beta_na_n+\gamma_na_{n-1}+\delta_na_{n-2}=0$ ($a_{-1}=a_{-2}=0$) with
\begin{align}
    \alpha_n={}&r_+(n+1)(n+1+2b),\notag\\
    \beta_n={}&-(2r_++r_-)n^2+2\bigl[b(r_--4r_+)+2r_--r_+\bigr]n\notag\\
    &+\tilde q_2-Ar_+-3r_-+2b(3r_--2r_+)\notag\\
    &-8b^2(r_+-r_-),\notag\\
    \gamma_n={}&(r_++2r_-)n^2\notag\\
    &-2\Bigl[\tfrac{b}{r_+}\bigl(3r_-^2-4r_+r_--2r_+^2\bigr)+5r_-\Bigr]n\notag\\
    &+Ar_--\tilde q_2+12r_--r_++\tfrac{10br_-}{r_+}(r_--2r_+)\notag\\
    &+\tfrac{4b^2(r_+-r_-)}{r_+}(r_++3r_-),\notag\\
    \delta_n={}&-r_-(n-3-4iM\omega)(n-3+2b),
    \label{eq:rnrec}
\end{align}
where $A=\ell(\ell+1)$. For $Q=0$, $\delta_n=0$ and Leaver's Schwarzschild recurrence is recovered. The factorized $\alpha_n$ and $\delta_n$ have the structure of the KN coefficients~\eqref{eq:cexplicit}, with $r_\pm$ in place of $B_\pm$. At a Matsubara frequency $2b=-j$, so $\alpha_{j-1}=0$ and the row $n=j-1$ reads $0=-\Sigma$ with $\Sigma=\beta_{j-1}a_{j-1}+\gamma_{j-1}a_{j-2}+\delta_{j-1}a_{j-3}$, and the ingoing solution has a logarithm unless $\Sigma=0$. The recurrence is solved by the continued fraction~\eqref{eq:Fk} of Sec.~\ref{sm:knrad}, with $C_2=-2i\omega r_+-\tfrac34$ in the tail~\eqref{eq:tail}.

%%%%%%%%%%%%%%%%%%%%%%%%%%%%%%%%%%%%%%%%%%%%%%%%%%%
\subsection{Roots on the axis away from a Matsubara frequency}\label{sm:axis}
%%%%%%%%%%%%%%%%%%%%%%%%%%%%%%%%%%%%%%%%%%%%%%%%%%%
On the NIA the recurrence is real and the two tails~\eqref{eq:tail} are complex conjugates. The solution regular at the horizon is unique and real there, so its components along the two tails are conjugate, and the condition continued from the right, that the component along the growing tail vanishes, implies the one from the left, and the series terminates, as in Kerr~\cite{Cook:2016ngj}. A series of degree $D$ terminates only if $\delta_{D+2}=0$ in Eq.~\eqref{eq:rnrec}, i.e., at a Matsubara frequency or at $4iM\omega=D-1$. The latter plays at infinity the role that $\omega=\omega^{\rm MM}_j$ plays at the horizon. There $e^{2i\omega r_*}\simeq e^{2i\omega r}r^{4iM\omega}$ becomes $e^{2i\omega r}$ times an integer power of $r$, as $e^{2i\omega r_*}\propto(r-r_+)^{i\omega/\kappa_+}$ does at the horizon when $i\omega/\kappa_+=j$. In Schwarzschild, where $\kappa_+=1/(4M)$, the two conditions coincide. The solution is then $e^{-i\omega r_*}e^{2i\omega r}P_D(r)/r$ with a polynomial $P_D$ of degree $D$, ingoing at the horizon and outgoing at infinity. The first crossing of $8_0$ is of this kind. For $D=8$ and $M\omega=-7i/4$, the rows $0\le n\le D+2$ of Eq.~\eqref{eq:rnrec} restricted to $a_0,\dots,a_D$ have a null vector at $q=0.622868608$, while $\omega_{\rm AS}=-1.7392i/M$ there. We find no other mode of this type for $M\omega=-iN'/4$ with $3\le N'\le12$ and $0<q<1$. Exactly at a Matsubara frequency the ingoing solution is not unique. Where its logarithm is absent the regular solutions form a two-dimensional space, and the root touches the axis if this space contains a real terminating solution and crosses it otherwise.

%%%%%%%%%%%%%%%%%%%%%%%%%%%%%%%%%%%%%%%%%%%%%%%%%%%
\subsection{Adjacent-sheet modes at small charge}\label{sm:smallq}
\begin{figure}[t]
    \includegraphics[width=\columnwidth]{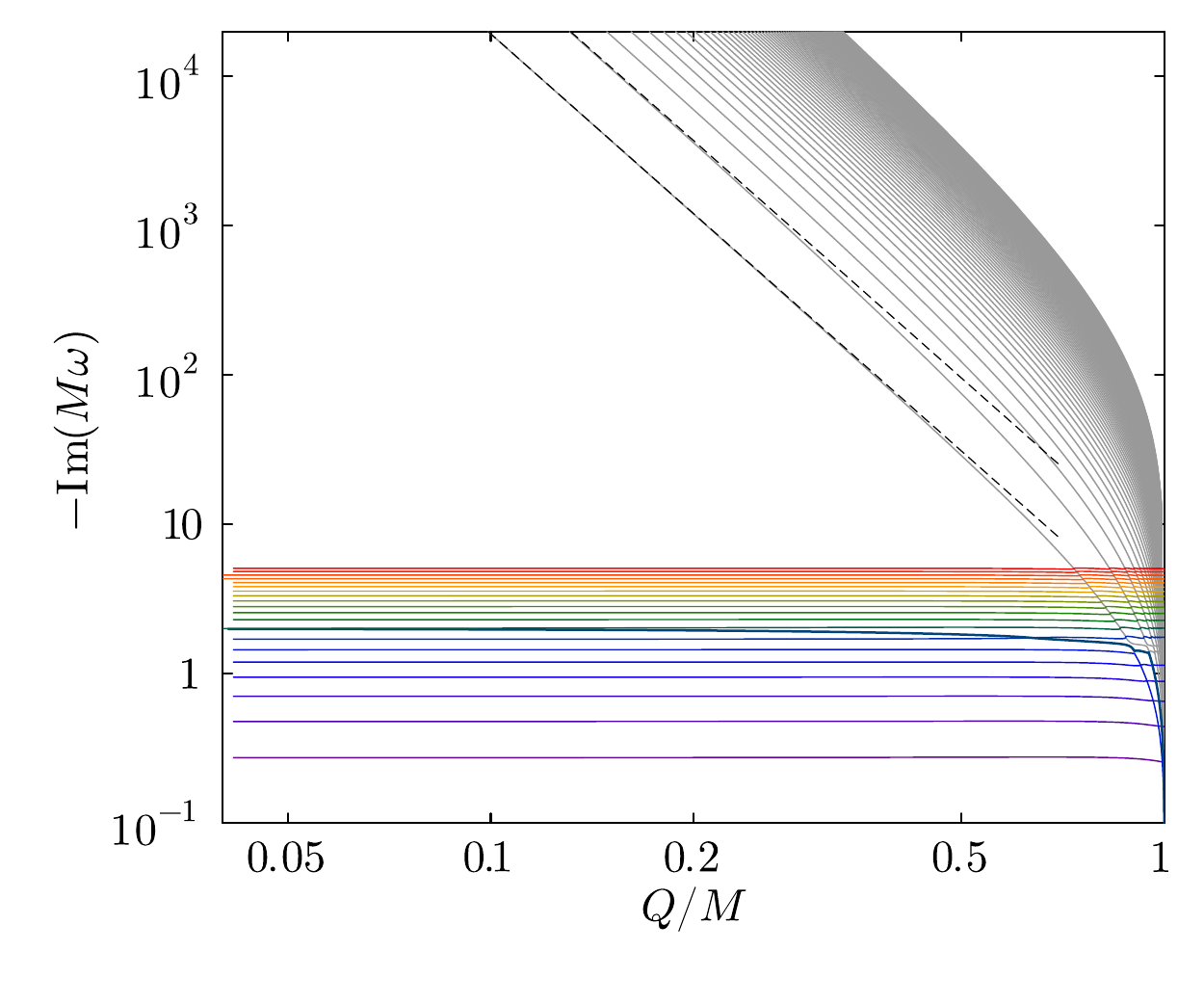}
    \caption{\label{fig:xksmallq}Gravitational-led $\ell=2$ RN QNMs toward small charge, $-\operatorname{Im}(M\omega)$ against $Q/M$ on logarithmic axes. The overtones $n=0$--$20$ and $8_0$ (colored as in Fig.~\ref{fig:rnq}) keep a finite damping, while the $X_k$ (gray) sink as $Q^{-4}$. The dashed lines are $|\operatorname{Im}\tilde\omega_k|(M/Q)^4$ for $k=1$ and $2$, where $\tilde\omega_k=\lim_{q\to0}q^4M\omega$ of $X_k$.}
\end{figure}

%%%%%%%%%%%%%%%%%%%%%%%%%%%%%%%%%%%%%%%%%%%%%%%%%%%
Figure~\ref{fig:xksmallq} shows the modes toward small charge. While the overtones and $8_0$ keep a finite damping as $q\to0$, the $X_k$ sink as $q^{-4}$, with $q^4M\omega\to\tilde\omega_k$, where $\tilde\omega_1=-0.30001-1.93174i$ and $\tilde\omega_2=-0.27635-5.95716i$~\cite{Kubota:2026kn}. We followed $X_1$ to $q=0.0468$, where $M\omega=-62066-402702i$, $X_2$ to $q=0.0620$, and $X_3$--$X_{70}$ to $M|\omega|\simeq(5$--$8)\times10^4$ at $q=0.12$--$0.25$. The real part diverges as well, so that the $X_k$ recede from the NIA along fixed directions in the complex plane.

%%%%%%%%%%%%%%%%%%%%%%%%%%%%%%%%%%%%%%%%%%%%%%%%%%%
\section{Change of the end type across an exceptional point}\label{sm:endtype}
\begin{figure*}[t]
    \includegraphics[width=\textwidth]{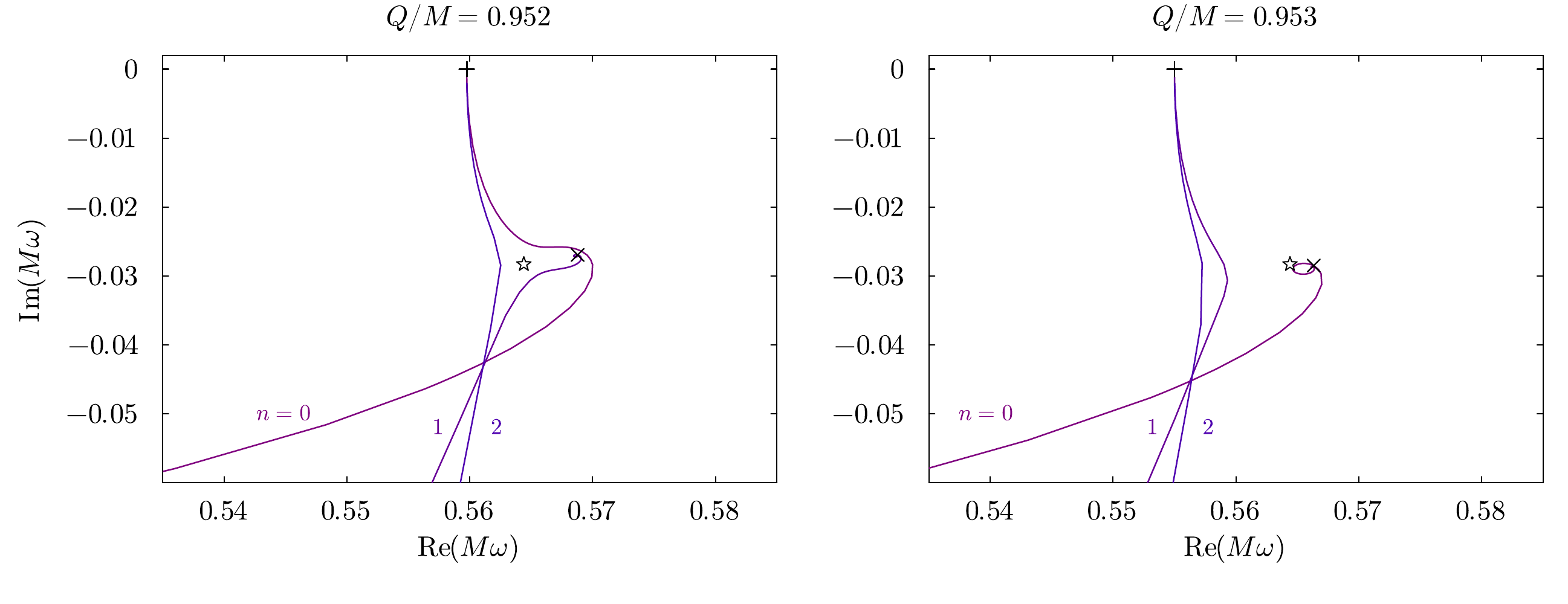}
    \caption{\label{fig:endtype}Gravitational-led $(\ell,m)=(2,2)$ KN QNMs $n=0$, $1$, and $2$ (colored as in Fig.~\ref{fig:rnq}) at $Q/M=0.952$ (left) and $0.953$ (right), followed in $a$ from $a=0$ (shown from $a/M=0.25$) to $\varepsilon=10^{-6}$. Crosses mark the extremal frequencies of the DMs, the plus signs mark $m\Omega_H$ at extremality, and the open star marks the EP of $n=0$ and $1$ at $Q_{\rm EP}/M=0.95236$.}
\end{figure*}

%%%%%%%%%%%%%%%%%%%%%%%%%%%%%%%%%%%%%%%%%%%%%%%%%%%
We classify a branch as a ZDM if $|\operatorname{Im}\omega|$ at the smallest $\varepsilon$ is less than $0.2$ times its value at $100\varepsilon$ (an exact $\sqrt\varepsilon$ scaling gives $0.1$), and as a DM otherwise. Figure~\ref{fig:endtype} shows the change of the end type of $n=0$ and $n=1$ between $Q/M=0.952$ and $0.953$. At $Q/M=0.952$, $n=1$ ends as the DM and $n=0$ and $n=2$ end as ZDMs at $m\Omega_H$. At $Q/M=0.953$, $n=0$ ends as the DM, at a nearby extremal frequency, and $n=1$ joins the ZDMs. Between the two charges lies the EP of $n=0$ and $1$ at $(a_{\rm EP},Q_{\rm EP})/M=(0.30411651,0.95236267)$ with $M\omega=0.56439823-0.02830455i$~\cite{Zhao:2026nce}, which we confirmed independently~\cite{Kubota:2026kn} and which agrees with the values reported in Ref.~\cite{Arcos:2026eis} to $10^{-4}$. The two paths at fixed $Q$ pass on opposite sides of this EP, and the two roots exchange their end types.

%%%%%%%%%%%%%%%%%%%%%%%%%%%%%%%%%%%%%%%%%%%%%%%%%%%
\section{Teukolsky--Starobinsky identity and algebraically special frequency}\label{sm:ts}
%%%%%%%%%%%%%%%%%%%%%%%%%%%%%%%%%%%%%%%%%%%%%%%%%%%
The sector $s=-2$ of Ref.~\cite{Motohashi:2026wac} has the first-order system~\eqref{eq:firstorder} with $\sigma=-1$ and the roles of $F_Q$ and $G_Q$ exchanged, for variables we call $w_{-2}$ and $w^\flat_{-2}$, and shares $\mu$ with $s=2$. We set $M=1$, write $F_\pm$ and $G_\pm$ for $F_Q$ and $G_Q$ at $\sigma=\pm1$, and follow the notation of Kalnins, Miller, and Williams~\cite{Kalnins:1989ts}, with the radial operators $\mathcal D_n=\partial_r-iK/\Delta+n\Delta'/\Delta$ and $\mathcal D_n^\dagger=\partial_r+iK/\Delta+n\Delta'/\Delta$. In terms of the functions
\begin{equation}
    P_{+2}=\Delta^2R_2,\qquad P_{-2}=R_{-2}=E\Delta^2w^\flat_{-2},
    \label{eq:Pdef}
\end{equation}
which reduce to the Teukolsky functions of the Weyl scalars $\psi_0$ and $\rho^{-4}\psi_4$ at $Q=0$, with $\rho=-1/(r-ia\cos\theta)$~\cite{Teukolsky:1973ha}, the two radial equations read
\begin{align}
    &\bigl[\Delta\mathcal D_{-1}F_+^{-1}\mathcal D_0^\dagger+6i\hat\omega(r-q^2)\bigr]P_{+2}=\hat\lambda P_{+2},\notag\\
    &\bigl[\Delta\mathcal D_{-1}^\dagger F_-^{-1}\mathcal D_0-6i\hat\omega(r-q^2)\bigr]P_{-2}=\hat\lambda P_{-2},
    \label{eq:Peig}
\end{align}
which reduce to Eq.~(6) of Ref.~\cite{Kalnins:1989ts} at $Q=0$ with $s=2$ and their $\lambda$ equal to $\hat\lambda$. The first is Eq.~\eqref{eq:radial} written with these operators. In Kerr the two operators are intertwined exactly,
\begin{align}
    \Delta^2\mathcal D_0^{\dagger4}\bigl[\Delta\mathcal D_{-1}\mathcal D_0^\dagger+6i\omega r\bigr]
    &=\bigl[\Delta\mathcal D_{-1}^\dagger\mathcal D_0-6i\omega r\bigr]\Delta^2\mathcal D_0^{\dagger4},\notag\\
    \Delta^2\mathcal D_0^4\bigl[\Delta\mathcal D_{-1}^\dagger\mathcal D_0-6i\omega r\bigr]
    &=\bigl[\Delta\mathcal D_{-1}\mathcal D_0^\dagger+6i\omega r\bigr]\Delta^2\mathcal D_0^4
    \label{eq:intertwK}
\end{align}
[Eqs.~(13) and (7) of Ref.~\cite{Kalnins:1989ts}], so that $\Delta^2\mathcal D_0^{\dagger4}$ maps $P_{+2}$ to a solution of $s=-2$ and $\Delta^2\mathcal D_0^4$ maps $P_{-2}$ to a solution of $s=2$. For $Q\neq0$ the weights $F_\pm^{-1}$ spoil this, and we construct the maps directly. With
\begin{align}
    &u_0=P_{+2},\qquad u_1=F_+^{-1}\mathcal D_0^\dagger u_0,\notag\\
    &v_0=\bar{\mathcal C}P_{-2},\qquad v_1=F_-^{-1}\mathcal D_0v_0
    \label{eq:uv}
\end{align}
[$u_0=Ew$, $u_1=Ew^\flat$, $v_0=\bar{\mathcal C}E\Delta^2w^\flat_{-2}$, and $v_1=\bar{\mathcal C}E\Delta w_{-2}$, since $\mathcal D_0^\dagger(Ef)=Ef'$ and $\mathcal D_0(Ef)=E(f'-2iKf/\Delta)$], Eq.~\eqref{eq:Peig} splits into
\begin{align}
    &\mathcal D_0^\dagger u_0=F_+u_1,\qquad \Delta\mathcal D_{-1}u_1=G_+u_0,\notag\\
    &\mathcal D_0v_0=F_-v_1,\qquad \Delta\mathcal D_{-1}^\dagger v_1=G_-v_0,
    \label{eq:Dsys}
\end{align}
and the two lines are exchanged by $i\to-i$. On solutions of the equation of $s=2$, $\mathcal D_0^\dagger$ maps the span of $u_0$ and $u_1$ into itself. By Eq.~\eqref{eq:Dsys} and $\mathcal D_0^\dagger-\mathcal D_{-1}=(\Delta'+2iK)/\Delta$,
\begin{align}
    \mathcal D_0^\dagger(\phi_0u_0+\phi_1u_1)={}&\Bigl(\phi_0'+\frac{G_+\phi_1}{\Delta}\Bigr)u_0\notag\\
    &+\Bigl(\phi_1'+F_+\phi_0+\frac{(\Delta'+2iK)\phi_1}{\Delta}\Bigr)u_1
    \label{eq:Daction}
\end{align}
for any functions $\phi_0$ and $\phi_1$. In Kerr, applying this four times gives $\Delta^2\mathcal D_0^{\dagger4}u_0$ as a combination of $u_0$ and $u_1$, which by Eq.~\eqref{eq:intertwK} solves the equation of $s=-2$. For $Q\neq0$ we write the solution of $s=-2$ as $v_0=T_{21} u_0+T_{22} u_1$ and $v_1=T_{11} u_0+T_{12} u_1$. Inserting this into the second line of Eq.~\eqref{eq:Dsys}, with Eq.~\eqref{eq:Daction}, $\mathcal D_0=\mathcal D_0^\dagger-2iK/\Delta$, and $\mathcal D_{-1}^\dagger=\mathcal D_0^\dagger-\Delta'/\Delta$, and comparing the coefficients of $u_0$ and $u_1$, we obtain
\begin{align}
    \Delta^2T_{21}'+\Delta(G_+T_{22}-2iKT_{21})&=\Delta^2F_-T_{11},\notag\\
    \Delta T_{22}'+\Delta F_+T_{21}+\Delta'T_{22}&=\Delta F_-T_{12},\notag\\
    \Delta T_{11}'-\Delta'T_{11}+G_+T_{12}&=G_-T_{21},\notag\\
    \Delta T_{12}'+\Delta F_+T_{11}+2iKT_{12}&=G_-T_{22} .
    \label{eq:Dcond}
\end{align}
The first two lines are algebraic in $T_{11}$ and $T_{12}$ and give them in terms of $T_{21}$ and $T_{22}$, and inserting them into the last two leaves a first-order system for $T_{21}$ and $T_{22}$ alone. Its solution with poles only at $r_\pm$ is
unique up to normalization~\cite{Kubota:2026kn},
\begin{equation}
    T_{2j}=\frac{N_{2j}}{\Delta},\qquad T_{1j}=\frac{N_{1j}}{\Delta^2}\qquad(j=1,2),
    \label{eq:Nsol}
\end{equation}
where the $N_{ij}$ are polynomials in $r$ of degrees $6$, $7$, $5$, and $6$ ($N_{11}$, $N_{12}$, $N_{21}$, $N_{22}$). The powers of $\Delta$ combine the factors $\Delta^2$ and $\Delta$ that $v_0$ and $v_1$ carry relative to $w^\flat_{-2}$ and $w_{-2}$ with the common denominator $\Delta^3$ of the map from $(w,w^\flat)$ of $s=2$ to that of $s=-2$. The power of this denominator is fixed by the outgoing solutions at the horizon. With $\xi=r-r_+$ and $\vartheta_+=(\omega-m\Omega_H)/\kappa_+$ they behave as $(w,w^\flat)\propto \xi^{i\vartheta_+}(\xi^2,\,g_2\xi)$ for $s=2$ and $\xi^{i\vartheta_+}(g_{-2}\xi^{-1},\,\xi^{-2})$ for $s=-2$, with constants $g_{\pm2}$, so that the map lowers the power of $w^\flat$ by three. We obtained the $N_{ij}$ for general $(\omega,\hat\lambda,a,Q,m)$ and give them explicitly in Ref.~\cite{Kubota:2026kn}. Their normalization is fixed below.

The map from $s=2$ to $s=-2$ is the first relation, $v_0=T_{21} u_0+T_{22} u_1$. With $u_0=P_{+2}$, $u_1=F_+^{-1}\mathcal D_0^\dagger P_{+2}$, and $v_0=\bar{\mathcal C}P_{-2}$ [Eq.~\eqref{eq:uv}] and with Eq.~\eqref{eq:Nsol}, it reads $\Delta^{-1}[N_{21}+N_{22}F_+^{-1}\mathcal D_0^\dagger]P_{+2}=\bar{\mathcal C}P_{-2}$. In Kerr, where $F_+=1$, applying Eq.~\eqref{eq:Daction} four times to $(\phi_0,\phi_1)=(1,0)$ reduces $\Delta^2\mathcal D_0^{\dagger4}u_0$ on solutions to a combination $\Delta^{-1}[N_{21}u_0+N_{22}u_1]$ with polynomials $N_{21}$ and $N_{22}$, the values of the $N_{ij}$ at $Q=0$. For $Q\neq0$ we normalize the $N_{ij}$ so that they are polynomials in $r$, $\hat\lambda$, $\hat\omega$, $q$, $a$, and $m$ without a common polynomial factor and reduce to these at $Q=0$. The last condition alone would leave a factor $f$ with $f|_{Q=0}=1$, which multiplies $\mathcal C\bar{\mathcal C}$ below by $f^2$ but does not move its zeros. Together with the first condition, it fixes the normalization, and the coefficient of $r^6$ in $N_{22}$ is $-8i\omega^3/(1-q^2)$. Hence, with the $N_{ij}$ at $Q=0$ in the Kerr lines,
\begin{align}
    &\text{Kerr}&\quad \Delta^2\mathcal D_0^{\dagger4}P_{+2}=\Delta^{-1}\bigl[N_{21}+N_{22}\mathcal D_0^\dagger\bigr]P_{+2}=\bar{\mathcal C}P_{-2},&\notag\\
    &\text{KN}&\quad \Delta^{-1}\bigl[N_{21}+N_{22}F_+^{-1}\mathcal D_0^\dagger\bigr]P_{+2}=\bar{\mathcal C}P_{-2}.&
    \label{eq:tsR}
\end{align}
The KN left side is $\mathcal L_+R_2$ of the main text, the reduced Kerr operator with $N$ at $Q\neq0$ and the weight $F_+^{-1}$. The only singularity of $\mathcal L_+$ besides $r_\pm$ is the apparent singularity $F_+=0$.

Conversely, the matrix of Eq.~\eqref{eq:Nsol} can be inverted. Combining $v_0=\Delta^{-1}(N_{21}u_0+N_{22}u_1)$ and $v_1=\Delta^{-2}(N_{11}u_0+N_{12}u_1)$ so that $u_1$ drops out,
\begin{align}
    \Delta^{-2}\bigl(N_{12}v_0-\Delta N_{22}v_1\bigr)&=\Delta^{-3}\bigl(N_{12}N_{21}-N_{11}N_{22}\bigr)u_0 \notag\\
    &=-\Delta^{-3}\det N\,u_0 .
\end{align}
The left side solves the equation of $s=2$, and multiplying every solution by a function gives a solution only if the function is constant, so $-\Delta^{-3}\det N$ does not depend on $r$. Defining the TS constant by $\mathcal C\bar{\mathcal C}\equiv-\Delta^{-3}\det N$, which fixes $\mathcal C$ for a given $\bar{\mathcal C}$, we obtain
\begin{align}
    &\text{Kerr}&\quad \Delta^2\mathcal D_0^4P_{-2}=\Delta^{-2}\bigl[N_{12}-\Delta N_{22}\mathcal D_0\bigr]P_{-2}=\mathcal CP_{+2},&\notag\\
    &\text{KN}&\quad\ \,\Delta^{-2}\bigl[N_{12}-\Delta N_{22}F_-^{-1}\mathcal D_0\bigr]P_{-2}=\mathcal CP_{+2},&
    \label{eq:tsRinv}
\end{align}
the KN line being $\mathcal L_-R_{-2}=\mathcal CR_2$ of the main text with $\mathcal L_-=\Delta^{-4}[N_{12}-\Delta N_{22}F_-^{-1}\mathcal D_0]$. These are the TS identities in the form of Eq.~(14) of Ref.~\cite{Kalnins:1989ts}, with $\mathcal C$ and $\bar{\mathcal C}$ in place of their $D_2$ and $D_2^*$. As there, the equations fix only the product $\mathcal C\bar{\mathcal C}$, and the split into $\mathcal C$ and $\bar{\mathcal C}$ depends on the relative normalization of $P_{+2}$ and $P_{-2}$, which we leave open. Composing the two gives, for solutions of Eq.~\eqref{eq:Peig},
\begin{widetext}
\begin{align}
    &\text{Kerr}&\quad \Delta^2\mathcal D_0^4\Delta^2\mathcal D_0^{\dagger4}P_{+2}=\Delta^{-2}\bigl[N_{12}-\Delta N_{22}\mathcal D_0\bigr]\Delta^{-1}\bigl[N_{21}+N_{22}\mathcal D_0^\dagger\bigr]P_{+2}=\mathcal C\bar{\mathcal C}P_{+2},&\notag\\
    &\text{KN}&\quad\ \,\Delta^{-2}\bigl[N_{12}-\Delta N_{22}F_-^{-1}\mathcal D_0\bigr]\Delta^{-1}\bigl[N_{21}+N_{22}F_+^{-1}\mathcal D_0^\dagger\bigr]P_{+2}=\mathcal C\bar{\mathcal C}P_{+2},&
    \label{eq:tscomp}
\end{align}
\end{widetext}
the KN line being $\mathcal L_-\mathcal L_+R_2=\mathcal C\bar{\mathcal C}R_2$. The fourth-order operators of Kerr, reduced on solutions, are replaced in KN by the first-order operators $\mathcal L_\pm$.

\bibliography{references}

\end{document}